\pdfoutput=1
\documentclass[11pt,a4paper]{article}

\usepackage[T1]{fontenc}
\usepackage{lmodern}
\usepackage[margin=26mm]{geometry}
\usepackage{amsmath,mathtools,amssymb,amsthm}
\usepackage{microtype}
\usepackage{graphicx,booktabs,tabularx,float}
\usepackage[font=small,labelfont=bf]{caption}
\usepackage{subfig}
\usepackage[numbers,sort&compress]{natbib}
\usepackage{xcolor}
\usepackage[hyphens]{url}
\definecolor{linkblue}{RGB}{21,65,112}
\usepackage[colorlinks=true,allcolors=linkblue]{hyperref}
\hypersetup{
  pdftitle={Complete Proof of the Peres Conjecture for Contextuality},
  pdfauthor={De-Ze Bu, Fu-Lin Wu and Zhen-Peng Xu},
  pdfkeywords={Kochen--Specker theorem; Peres conjecture; GHZ proofs; quantum contextuality; graph-theoretic approach}
}

\newtheorem{theorem}{Theorem}
\newtheorem{proposition}{Proposition}
\newtheorem{lemma}{Lemma}
\newtheorem{corollary}{Corollary}
\theoremstyle{definition}
\newtheorem{definition}{Definition}
\newcolumntype{L}{>{\raggedright\arraybackslash}X}

\newcommand{\C}{\mathbb C}
\newcommand{\R}{\mathbb R}
\newcommand{\Q}{\mathbb Q}
\newcommand{\F}{\mathbb F}
\newcommand{\Span}{\operatorname{span}}
\newcommand{\rank}{\operatorname{rank}}
\newcommand{\Bfour}{\mathsf B_4}
\newcommand{\ctx}[1]{\mathtt{#1}}
\newcommand{\code}[1]{\texttt{#1}}

\title{\Large\bfseries Complete Proof of the Peres Conjecture for Contextuality}
\author{De-Ze Bu\textsuperscript{1}, Fu-Lin Wu\textsuperscript{2} and Zhen-Peng Xu\textsuperscript{2,*}\\[0.6em]
  \small \textsuperscript{1}\,Stony Brook Institute, Anhui University, Hefei 230601, Anhui, China\\
  \small \textsuperscript{2}\,School of Physics, Anhui University, Hefei 230601, Anhui, China\\[0.2em]
  \small \textsuperscript{*}\,Correspondence: \href{mailto:zhen-peng.xu@ahu.edu.cn}{zhen-peng.xu@ahu.edu.cn}}
\date{}

\begin{document}
\maketitle

\begin{abstract}
We give a complete proof of the Peres conjecture that a Kochen--Specker (KS) demonstration of state-independent contextuality requires at least 18 rays in every complex dimension $d\geq 3$. Choosing a KS ray as the state leaves a Greenberger--Horne--Zeilinger (GHZ) proof on the other rays with nonzero probability. For a fixed number of KS rays, a lower bound on the size of this proof limits how many can be orthogonal to the chosen state. This bound and the classification of ten-ray GHZ proofs rule out the last possible counterexample, a 17-ray KS proof in dimension four. In dimension three, we show that a GHZ proof requires at least 14 rays and use exhaustive enumeration and exact geometric tests to raise the lower bound for complex KS proofs from 24 to 25 rays. Up to relabeling and a global unitary transformation, only the four-dimensional CEG18 configuration attains the global minimum of 18 rays, and only LBPC21 attains the six-dimensional minimum of 21 rays.
\end{abstract}

\section{Introduction}
The Kochen--Specker (KS) theorem shows that noncontextual value assignments cannot reproduce the predictions of quantum mechanics for projective measurements~\cite{Bell1966,KochenSpecker1967}. A finite set of rays suffices to demonstrate this incompatibility. The original construction used 117 rays in dimension three~\cite{KochenSpecker1967}. Several simpler proofs followed~\cite{Mermin1990,Mermin1993,Cabello1994}. Peres gave constructions with 33 rays in dimension three and 24 rays in dimension four~\cite{Peres1991}. Kernaghan reduced the latter number to 20~\cite{Kernaghan1994}. Conway and Kochen found a KS set of 31 rays in $\R^3$, so 31 rays also suffice in $\C^3$~\cite{Peres1991,Peres1993}. In dimension four, Cabello, Estebaranz, and Garc\'ia-Alcaine gave an 18-ray construction, CEG18~\cite{CabelloEtAl1996}. This construction therefore gives an upper bound of 18 on the minimum over all dimensions. Peres suggested that this record would stand~\cite{Peres2003}. The Peres conjecture states that every KS proof requires at least 18 rays, irrespective of the dimension~\cite{XuChenGuehne2020}. The dimension-specific questions are how many rays a KS proof requires and which configurations attain that minimum.

In the graph-theoretic approach to contextuality, adjacent vertices represent mutually exclusive events~\cite{CabelloSeveriniWinter2014}. For a KS proof, the vertices represent rays, and orthogonal pairs are adjacent. A noncontextual assignment selects exactly one ray in each complete measurement context, and the selected rays are pairwise nonorthogonal~\cite{KochenSpecker1967,XuChenGuehne2020}. Xu et al.\ stated the 18-ray lower bound for all dimensions and used the connection between KS and Greenberger--Horne--Zeilinger (GHZ) proofs of contextuality to establish it for $d\geq5$~\cite{XuChenGuehne2020}. In dimension three they invoked the lower bound of 22 for real rays due to Uijlen and Westerbaan~\cite{UijlenWesterbaan2016}. In dimension four they relied on the enumeration of Pavi\v{c}i\'c et al.~\cite{PavicicEtAl2005}, who tested realizability over the reals. Kirchweger et al.\ later raised the three-dimensional lower bound to 24 for real rays~\cite{KirchwegerEtAl2023}, and Li et al.\ established the same bound for both real and complex rays~\cite{LiBrightGanesh2024}. Li and Ganesh have since obtained the lower bound of 25 for real rays~\cite{LiGanesh2026}. In four dimensions, the earlier bounds left open whether 17 complex rays could suffice.

We begin with closed-neighborhood deletion, which turns a KS proof into a GHZ proof by choosing one ray as the proof state and removing it and all rays orthogonal to it. This relates the size of the residual proof to the degree of the chosen vertex. We classify ten-ray GHZ proofs and determine which dimensions admit them. We then derive general maximum-degree bounds for KS graphs and sharpen them in dimension three.

In $\C^3$, we use the degree bounds and an exact search to exclude 24-ray KS proofs. This gives $m_3\geq25$, where $m_d$ is the minimum KS cardinality in $\C^d$. In $\C^4$, the geometry of the ten-ray residuals excludes 17 rays, completing the proof of the Peres conjecture over the complex field. Only CEG18 in dimension four attains the global minimum of 18 rays. In $\C^6$, Lison\v{e}k, Badzi\k{a}g, Portillo, and Cabello constructed a 21-ray KS proof (LBPC21)~\cite{LisonekEtAl2014}. We prove that $m_6=21$ and that every 21-ray KS proof in this dimension is equivalent to LBPC21. In both cases the search determines the orthogonality graph up to relabeling. The CEG18 graph is \emph{rigid} in $\C^4$, meaning that any two realizations with the same labeling are related by a global unitary transformation~\cite{YuOh2011,XuSahaBhartiCabello2024}. In $\C^6$, the LBPC21 graph determines the ray configuration up to relabeling and a global unitary transformation.

\section{Preliminaries}
\label{sec:preliminaries}

\subsection{Rays, Contexts, and Orthogonality Graphs}

Both KS and GHZ proofs in this work use rays. A ray is a one-dimensional subspace of $\C^d$. We represent it by a unit ket $|r\rangle$ or, equivalently, by its projector $P_r=|r\rangle\langle r|$. Proportional kets represent the same ray. For a set $A$ of rays, $\Span(A)$ denotes their linear span. A \emph{context} is a set of mutually orthogonal rays. A context is \emph{complete} when its $d$ rays form an orthonormal basis.

\begin{definition}[KS proof]
\label{def:ks-proof}
A $d$-dimensional KS proof is a finite set $\mathcal R$ of distinct rays in $\C^d$ for which there exists no function $f:\mathcal R\to\{0,1\}$ satisfying
\begin{itemize}
    \item $f(|r\rangle)+f(|s\rangle)\leq 1$ whenever $|r\rangle,|s\rangle\in\mathcal R$ satisfy $\langle r|s\rangle=0$;
    \item $\sum_{|r\rangle\in C} f(|r\rangle)=1$ for every complete context $C\subseteq\mathcal R$.
\end{itemize}
\end{definition}
KS proofs demonstrate contextuality independently of the quantum state. A GHZ proof uses a chosen state to obtain an all-versus-nothing contradiction and may involve incomplete contexts~\cite{XuChenGuehne2020}.

\begin{definition}[GHZ proof]
\label{def:ghz-proof}
A $d$-dimensional GHZ proof is a triple $(\mathcal R,\mathcal A,\lvert\psi\rangle)$, where $\mathcal R$ is a finite set of distinct rays in $\C^d$, $\mathcal A$ is a family of contexts contained in $\mathcal R$ that need not be complete, and $\lvert\psi\rangle$ is a unit vector satisfying
\begin{equation}\label{eq:ghzqc}
  \lvert\psi\rangle\in\Span(A)\quad \text{for }A\in\mathcal A,
 \qquad
 \langle\psi\rvert P_r\lvert\psi\rangle \geq 0\quad \text{for }|r\rangle\in\mathcal R.
\end{equation}
Moreover, there is no function $f:\mathcal R\to\{0,1\}$ satisfying
\begin{itemize}
    \item $f(|r\rangle)+f(|s\rangle)\leq 1$ whenever $|r\rangle,|s\rangle\in\mathcal R$ satisfy $\langle r|s\rangle=0$;
    \item $\sum_{|r\rangle\in A} f(|r\rangle)=1$ for every $A\in\mathcal A$.
\end{itemize}
\end{definition}
By the Born rule, the probability of the outcome associated with ray $r$ in the proof state $|\psi\rangle$ is $\langle\psi|P_r|\psi\rangle$. Since this state lies in the span of each selected context, the probabilities of its outcomes sum to one even when the context is incomplete.

The \emph{orthogonality graph} $G(\mathcal R)$ of a finite ray set $\mathcal R$ has one vertex for each ray and an edge precisely when the corresponding rays are orthogonal. In the searches, a \emph{constraint graph} specifies which pairs must be orthogonal. An \emph{orthogonal ray representation} of such a graph $G$ assigns a unit ket $|r_u\rangle\in\C^d$ to each $u\in V(G)$ so that $\langle r_u|r_v\rangle=0$ whenever $(u,v)\in E(G)$. Distinct vertices must represent distinct rays. A pair of rays may also be orthogonal when the constraint graph has no edge between them. The representation is \emph{faithful} if its full orthogonality graph equals $G$ and \emph{nonfaithful} if it has additional orthogonal pairs. Unless stated otherwise, all ray representations considered here are faithful.

For $A\subseteq V(G)$, write $\Span(A) =\Span\{|r_u\rangle:u\in A\}$ and $P_u=|r_u\rangle\langle r_u|$ for convenience, and let $\mathcal K_d(G)$ be the family of $d$-vertex cliques.
Then complete contexts correspond exactly to the members of $\mathcal K_d(G)$. A finite faithful ray representation of $G$ is a KS proof precisely when there is no function $f:V(G)\to\{0,1\}$ such that
\begin{equation}\label{eq:kscc}
 f(u)+f(v)\leq1\quad\text{for }(u,v)\in E(G),
 \qquad
 \sum_{u\in C}f(u)=1\quad \text{for } C\in\mathcal K_d(G).
\end{equation}
The graph $G$ is then called a \emph{KS graph}. A function satisfying Eq.~\eqref{eq:kscc} is a noncontextual hidden-variable (NCHV) assignment. It assigns each ray the same value in every context containing it. The vertices assigned $1$ form a \emph{stable set}, meaning that no two are adjacent. A stable set that meets every member of a given family of contexts is a \emph{stable transversal}. It meets each context exactly once because every pair of vertices in a context is adjacent. Thus a stable transversal gives an NCHV assignment by assigning $1$ to its vertices and $0$ to all others. We call the graph--context pair $(G,\mathcal A)$ \emph{uncolorable} if no such assignment exists for the specified family $\mathcal A$.

For a GHZ proof, the pair $(G,\mathcal A)$ must be uncolorable, and the common proof state must satisfy Eq.~\eqref{eq:ghzqc}. The requirement in Eq.~\eqref{eq:kscc} to assign $1$ to exactly one ray applies only to the contexts in $\mathcal A$.

\begin{definition}
\label{def:matching}
A \emph{matching} in a graph $G$ is a set $M\subseteq E(G)$ of edges with pairwise disjoint endpoints. A vertex is \emph{covered} by $M$ if it is an endpoint of an edge in $M$. A matching is \emph{perfect on} $U\subseteq V(G)$ if its covered vertices are exactly $U$. In particular, a perfect matching of $G$ covers every vertex of $G$.
\end{definition}

\subsection{Closed-Neighborhood Deletion and Vertex Minimality}

Let $m_d$ be the minimum number of rays in a KS proof over $\C^d$. One way to bound $m_d$ is to select a ray of a KS proof as the proof state and remove its closed neighborhood. Xu et al.\ showed that this gives a GHZ proof on fewer rays~\cite{XuChenGuehne2020}.
\begin{definition}
For $v\in V(G)$, let $N_G(v)$ be its open neighborhood and $N_G[v]=N_G(v)\cup\{v\}$ its closed neighborhood. The \emph{closed-neighborhood deletion} at $v$ is
\begin{equation}
 G\ominus v:=G[V(G)\setminus N_G[v]].
\end{equation}
\end{definition}
Closed-neighborhood deletion removes every complete context containing $v$. A complete context $C$ without $v$ leaves a residual context $C\setminus N_G[v]$. Different complete contexts may yield the same residual set, so we retain the indexed family
\begin{equation}
 \mathcal D_v:= \bigl(C\setminus N_G[v]\bigr)_{C\in\mathcal K_d(G),\ v\notin C}.
 \label{eq:residual-family}
\end{equation}

\begin{lemma}[\cite{XuChenGuehne2020}]
\label{lem:cnd}
Let $G$ be a KS graph of a $d$-dimensional KS proof over $\C$. For every $v\in V(G)$, $(G\ominus v,\mathcal D_v,|r_v\rangle)$ is a GHZ proof.
\end{lemma}

For a residual context $A$ inherited from a complete context $C$ avoiding $v$, the \emph{completion set} $Q_A=C\cap N_G(v)$ has $d-|A|$ vertices. Their rays are mutually orthogonal and orthogonal to $\Span(A)$. The completion set is taken relative to the chosen $C$.

A KS graph is \emph{vertex-minimal} if none of its proper induced subgraphs is a KS graph. In particular, every KS proof of minimum cardinality in its dimension has a vertex-minimal graph. By definition, every KS graph contains a vertex-minimal induced KS subgraph, so cardinality lower bounds may be proved within the class of vertex-minimal KS graphs.

\begin{lemma}
\label{lem:vertex-minimal-support}
A vertex-minimal KS graph is connected, and every vertex belongs to at least one complete context.
\end{lemma}

\begin{proof}
Suppose that $G$ is disconnected. By vertex-minimality, each connected component admits a function taking values in $\{0,1\}$ that satisfies both conditions in Eq.~\eqref{eq:kscc}. Every edge and every complete context lies in a single component, so these functions together satisfy both conditions on $G$. This contradicts the definition of a KS graph.

Now suppose that a vertex $v$ belongs to no complete context. By vertex-minimality, there is a function $f:V(G-v)\to\{0,1\}$ satisfying Eq.~\eqref{eq:kscc} on $G-v$. Extend it to $G$ by setting $f(v)=0$. Then $f(u)+f(v)\leq1$ on every edge incident to $v$, and every complete context of $G$ is already a complete context of $G-v$. Thus the extended function satisfies both conditions on $G$, again a contradiction.
\end{proof}

\section{Minimal GHZ Proofs}
\label{sec:tenray}

Each ray in the set $\mathcal R$ of a GHZ proof represents one measurement event and is counted once even if it belongs to several contexts. The proof state is specified separately. Let $g_d$ denote the minimum number of such events in a GHZ proof over $\C^d$. Cabello et al.\ gave a state-specific proof with ten rays~\cite{CabelloEtAl1996}. Xu et al.\ obtained a ten-ray GHZ proof from CEG18 and proved the general bound $g_d\geq10$~\cite{XuChenGuehne2020}. In a hypothetical 17-ray KS proof in $\C^4$, choosing a ray with the most orthogonal partners as the proof state would leave exactly ten rays, as the degree bounds in Section~\ref{sec:degree} show. We therefore classify the ten-ray GHZ proofs and determine the dimensions in which they can be realized.

\subsection{Classification at Ten Rays}

\begin{figure}[t]
\centering
\subfloat[$H_1$]{%
 \includegraphics[height=0.30\linewidth]{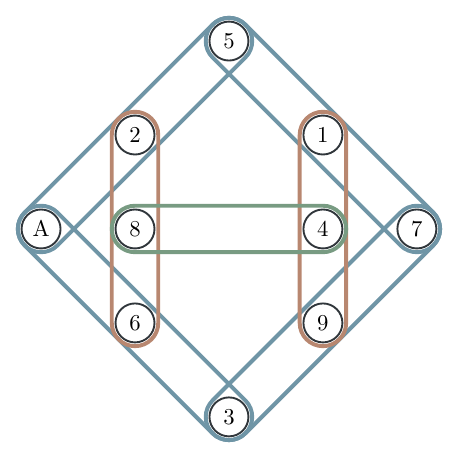}}%
\hfill
\subfloat[$H_2$]{%
 \includegraphics[height=0.30\linewidth]{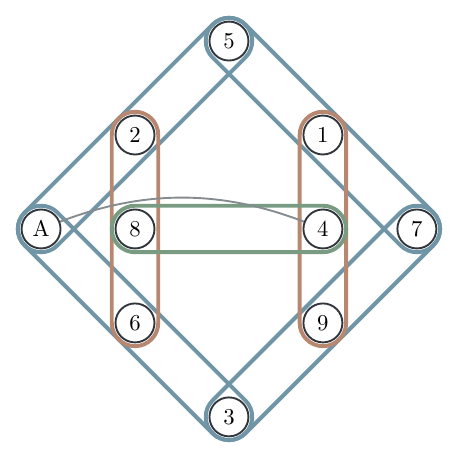}}%
\hfill
\subfloat[$H_3$]{%
 \includegraphics[height=0.30\linewidth]{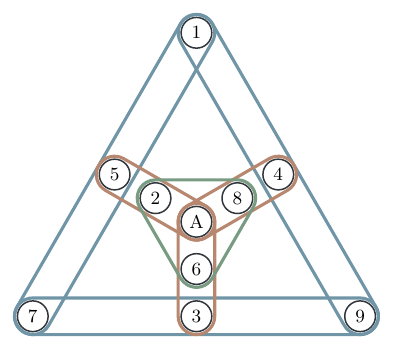}}
\par\vspace{0.35em}
\subfloat[$H_4$]{%
 \includegraphics[height=0.30\linewidth]{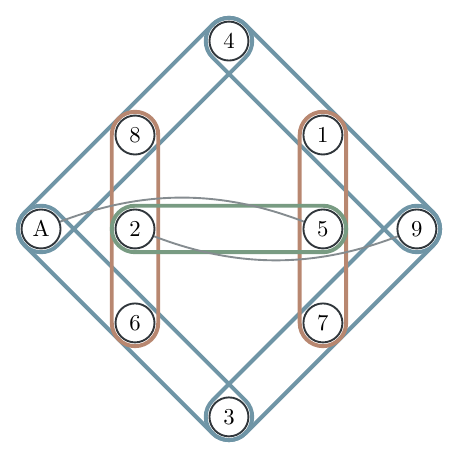}}%
\hspace{1.0cm}%
\subfloat[$H_5$]{%
 \includegraphics[height=0.30\linewidth]{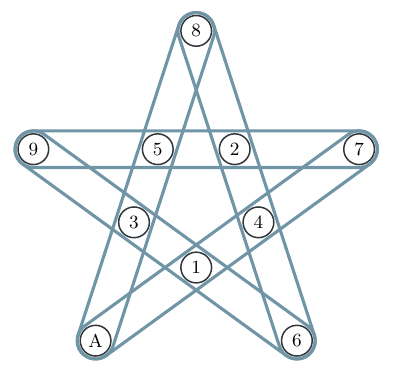}}
\caption{The five ten-ray GHZ constraint graphs: (a) $H_1$; (b) $H_2$; (c) $H_3$; (d) $H_4$; (e) $H_5$. Each block represents a context. For a pair of vertices not contained in a common block, an edge imposes orthogonality, whereas the absence of an edge imposes no constraint.}
\label{fig:five-ghz}
\end{figure}

Let $G$ be the full orthogonality graph of the ten rays in a GHZ proof. Among the contexts of the proof, choose a family $\mathcal A$ minimal under inclusion for which $(G,\mathcal A)$ is uncolorable. Removing any one of the chosen contexts then permits an assignment satisfying the remaining constraints. The enumeration in Appendix~\ref{app:ghz-search} yields the five graph--context pairs $H_1,\ldots,H_5$ in Figure~\ref{fig:five-ghz}, with each graph recording the imposed orthogonalities.

We next ask whether the imposed orthogonalities and selected contexts determine the rays and their common proof state. For each graph--context pair, projecting the proof state onto ray $j$ gives the event vector $|y_j\rangle=P_j|\psi\rangle$. We consider the Hermitian Gram matrix $\mathcal G$ of the ten event vectors and the proof state. The imposed orthogonalities give $\mathcal G_{ij}=0$ on the edges, and $P_i^2=P_i$ gives $\mathcal G_{i,11}=\mathcal G_{ii}$. For each selected context $C$ we have $\sum_{j\in C}|y_j\rangle=|\psi\rangle$, which gives the linear equations
\[
 \sum_{j\in C}\mathcal G_{kj}=\mathcal G_{k,11}
 \qquad (k=1,\ldots,11).
\]
The exact feasibility checks in Appendix~\ref{app:gram} leave one Hermitian Gram matrix for each of the five pairs. A Gram factorization thus determines the event vectors and the proof state up to a unitary transformation on their span. Since each event has positive probability, its projected vector is nonzero and can be normalized to recover the ray. The realizations of $H_1$ and $H_2$ have additional orthogonal pairs. Adding an edge for every such pair and retaining the selected contexts gives the \emph{closure} of each realized graph--context pair. Both closures are isomorphic to $H_4$. The faithful cases are therefore $H_3,H_4,H_5$. The rank of each Gram matrix gives the dimension spanned by the event vectors and the proof state. Every realization requires at least this dimension, and the Gram factorization attains it.

\begin{proposition}
\label{prop:tenray}
The minimal dimension of the realization of orthogonality in the GHZ proofs for $H_3$ and $H_4$ is $4$, and that for $H_5$ is $6$.
\end{proposition}
The dimensions refer to GHZ realizations of the indicated orthogonality graphs and context families with a common proof state.

In Figure~\ref{fig:five-ghz} the label $A$ denotes vertex $10$, and concatenated labels such as $\ctx{157}$ denote sets of vertices. The span and complement identities needed to complete the residual contexts are given in Appendix~\ref{app:ghz-geometry}.

\subsection{Restrictions from Dimension}
\label{sec:ghz-dimension}

Proposition~\ref{prop:tenray} gives $g_d=10$ for every $d\geq4$. Since none of $H_3$, $H_4$, and $H_5$ can be realized in dimension three, we have $g_3\geq11$. Geometric restrictions in dimension three improve this bound further.

In $\C^3$, two distinct rays have a one-dimensional common orthogonal complement. Thus two vertices have at most one common neighbor, which rules out four-cycles. Every event in a minimum-order GHZ proof has positive probability by Lemma~\ref{lem:ghz-irredundant}. If two selected contexts of size two share a ray $|r_a\rangle$, and their other rays are $|r_b\rangle$ and $|r_c\rangle$, then
\[
 P_b|\psi\rangle=(I-P_a)|\psi\rangle=P_c|\psi\rangle.
\]
The common vector is nonzero, so $|r_b\rangle$ and $|r_c\rangle$ represent the same ray. Thus the edges of the two-ray contexts form a matching. No edge of this matching lies in a triangle, since a third ray orthogonal to both endpoints would have zero probability. An exhaustive search under these restrictions, followed by exact Gram-matrix tests, excludes all orders through 13 and gives $g_3\geq14$. Appendix~\ref{app:ghz-three} gives the details.

\section{Maximum-Degree Bounds for KS Graphs}
\label{sec:degree}

The number of rays left by closed-neighborhood deletion decreases as the degree of the deleted vertex increases. The lower bound on the size of this residual GHZ proof therefore controls the maximum degree of the KS graph.

\subsection{General Bounds}

Write $n=|V(G)|$ and $\Delta=\Delta(G)$. By Lemma~\ref{lem:vertex-minimal-support}, a vertex-minimal KS graph has clique number $d$. A stable-set theorem then gives a lower bound on its maximum degree.

\begin{lemma}
\label{lem:cek}
Every vertex-minimal $d$-dimensional KS graph satisfies
\begin{equation}
 \Delta\geq\left\lfloor\frac{3d}{2}\right\rfloor.
 \label{eq:cek-bound}
\end{equation}
\end{lemma}

\begin{figure}[H]
\centering
\includegraphics[width=0.48\columnwidth]{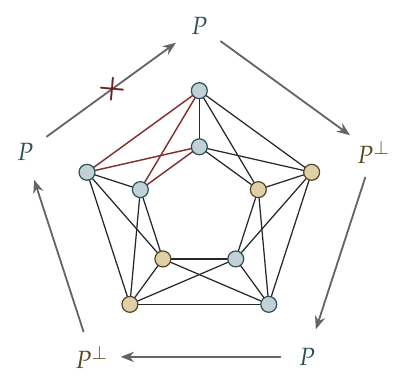}
\caption{An illustrative example of the exceptional family, $K_2\boxtimes C_5$, drawn as five two-vertex fibers. Black and red graph edges denote orthogonality, with red highlighting the closing join. Consecutive fibers would span complementary two-dimensional subspaces in $\C^4$; the outer cycle records their forced alternation between $P$ and $P^\perp$, whose odd-cycle closure would require $P\perp P$.}
\label{fig:k2xc5}
\end{figure}

\begin{proof}
Suppose that $\Delta<\lfloor 3d/2\rfloor$. Since the clique number is $\omega=d$, we have $\omega\geq\tfrac23(\Delta+1)$. Christofides, Edwards, and King~\cite{ChristofidesEtAl2013} proved that a connected graph satisfying this inequality has a stable set meeting every maximum clique, apart from the exceptional graphs $K_{\omega/2}\boxtimes C_{2k+1}$ with $k\geq2$.

Since the complete contexts are precisely the maximum cliques, such a stable set would be a stable transversal of the complete contexts. Assigning $1$ to its vertices and $0$ elsewhere would therefore give an NCHV assignment satisfying Eq.~\eqref{eq:kscc}, contrary to the KS property.

The exceptional family requires even $d=2t$. In an orthogonal realization in $\C^d$, each copy of $K_t$ spans a $t$-dimensional subspace, and consecutive copies around the cycle span orthogonal complements of one another. Alternating these complementary subspaces around an odd cycle would force a subspace to be orthogonal to itself. Figure~\ref{fig:k2xc5} illustrates the smallest exceptional case. This rules out the exceptional graphs and proves Eq.~\eqref{eq:cek-bound}.
\end{proof}

Closed-neighborhood deletion and the ten-ray lower bound for GHZ proofs~\cite{XuChenGuehne2020} give a complementary upper bound on the degree.
\begin{lemma}
\label{lem:cnd-degree}
The orthogonality graph of every $n$-ray KS proof satisfies
\begin{equation}
 \Delta\leq n-11.
 \label{eq:cnd-degree}
\end{equation}
\end{lemma}

\begin{proof}
For any vertex $v$, Lemma~\ref{lem:cnd} produces a GHZ proof on $n-\deg(v)-1$ rays. Since any GHZ proof consists of at least $10$ rays, we have $n-\deg(v)-1\geq10$. Taking $v$ of maximum degree proves the claim.
\end{proof}

Keeping the dimension-dependent GHZ minimum in the same argument gives
\begin{equation}
 \Delta\leq n-g_d-1 .
 \label{eq:cnd-degree-by-dimension}
\end{equation}
Combining Lemma~\ref{lem:cek} with Eq.~\eqref{eq:cnd-degree-by-dimension} gives $m_d\geq\lfloor3d/2\rfloor+g_d+1$. Substituting $g_3\geq14$ and $g_d=10$ for $d\geq4$ gives the following preliminary bounds.

\begin{corollary}
\label{cor:preliminary}
The minimum KS cardinality $m_d$ satisfies
\begin{equation}
m_3\geq19,\qquad m_4\geq17,\qquad m_5\geq18,\qquad m_6\geq20.
 \label{eq:preliminary}
\end{equation}
\end{corollary}

At the preliminary orders $17,18,20$ in dimensions $4,5,6$, respectively, the degree bounds coincide and give $\Delta=6,7,9$. In each of those three cases, closed-neighborhood deletion at a maximum-degree vertex leaves exactly ten rays. Proposition~\ref{prop:tenray} determines which ten-ray graph--context pairs can occur in each dimension.
In dimension five, the lower bound improves to $m_5\geq19$, as proved in Appendix~\ref{app:lower-bounds}.
\subsection{Sharper Bounds in Dimension Three}
\label{sec:degree-three}

Combining $g_3\geq14$ from Appendix~\ref{app:ghz-three} with Eq.~\eqref{eq:cnd-degree-by-dimension} gives $\Delta\leq n-15$ in $\C^3$. In particular, $\Delta\leq9$ at order 24. The exclusion of four-cycles and the minimum-degree bound have been used in earlier searches for three-dimensional KS sets~\cite{ArendsEtAl2011,UijlenWesterbaan2016,LiBrightGanesh2024}. We give the arguments for complex rays and derive bounds on the maximum degree.

\begin{lemma}
\label{lem:m3-structure}
Let $G$ be a vertex-minimal KS graph of at most 24 distinct rays in $\C^3$, with $n=|V(G)|$. Then $G$ has minimum degree $\delta(G)\geq3$ and no four-cycle. Its maximum degree $\Delta=\Delta(G)$ satisfies
\begin{equation}
 4\leq \Delta\leq\left\lfloor\frac{n-1}{2}\right\rfloor.
 \label{eq:m3-range}
\end{equation}
\end{lemma}

\begin{proof}
By Lemma~\ref{lem:vertex-minimal-support}, every vertex lies in a triangle. A vertex $u$ of degree two thus has two adjacent neighbors $a,b$. By vertex-minimality, $G-u$ has an assignment $f$ satisfying Eq.~\eqref{eq:kscc}. We can extend it by setting $f(u)=1-f(a)-f(b)$. This satisfies the constraints on both edges incident to $u$ and on its only triangle, so $G$ would admit an NCHV assignment. Thus $\delta(G)\geq3$. As in Section~\ref{sec:ghz-dimension}, any two vertices have at most one common neighbor, excluding all four-cycles, including those with chords.

If $\Delta\leq3$, the triangles are disjoint, and the edges outside them form a matching. In a bipartite graph, join each triangle to its incident matching edges and to one private symbol for each of its unmatched vertices. Any $t$ triangles have at least $\lceil3t/2\rceil$ neighbors in this bipartite graph, since each neighbor accounts for at most two of their $3t$ vertices. Hall's theorem~\cite{Hall1935} matches each triangle to a distinct neighbor. Selecting the corresponding vertex in each triangle gives a stable transversal of the triangles, contradicting the KS property. Hence $\Delta\geq4$.

Now choose a maximum-degree vertex $v$ and write $R=G\ominus v$ and $k=|V(R)|$. Since $G$ has no four-cycle and no clique with four vertices, the edges of $G[N_G(v)]$ form a matching, and each vertex of $R$ has at most one neighbor in $N_G(v)$. Each neighbor of $v$ must have a neighbor in $R$ by the minimum-degree bound. These neighbors in $R$ are distinct, so $k\geq\Delta$. Together with $n=k+\Delta+1$, this gives Eq.~\eqref{eq:m3-range}.
\end{proof}

\section{A Lower Bound in Dimension Three}
\label{sec:m3}

In dimension three, complete contexts are orthogonal triples. The full orthogonality graph of a KS set therefore has no stable transversal of its triangles. We use the geometry of pairs of rays to restrict the possible graphs and then test the remaining candidates by exact computation.

For a vertex-minimal counterexample $G$, choose a maximum-degree vertex $v$ and set $R=G\ominus v$. The inherited contexts are the triangles of $R$ together with two-ray contexts. Each two-ray context comes from a triangle containing one neighbor of $v$. We claim that the two-ray contexts form a matching $M$ on edges outside the residual triangles. If two pairs share an endpoint $u$, their original triangles use the same neighbor $x$ of $v$. The partners of $u$ then have common neighbors $u$ and $x$, forming a four-cycle. A pair in a residual triangle would also have two common neighbors, one retained and one deleted. Since every residual vertex belongs to a triangle of $G$ that loses at most one vertex, the pairs cover all vertices outside the retained triangles. For each pair $\{u,w\}$, the original triangle gives $P_u|r_v\rangle+P_w|r_v\rangle=|r_v\rangle$. The retained triangles satisfy the corresponding three-term identity. These relations provide the geometric tests for the rooted search.

\begin{theorem}
\label{thm:dimension-three}
Every KS proof in $\C^3$ contains no less than $25$ rays.
\end{theorem}

\begin{proof}
Consider a vertex-minimal counterexample in the range of Lemma~\ref{lem:m3-structure}. For $n\leq23$, we enumerate the residual graphs, their inherited matchings, and the possible neighborhoods of a maximum-degree vertex. In a realization, the inherited matching must be the unique perfect matching on its endpoints. The proof of this restriction and the reconstruction of the deleted neighborhood are given in Appendix~\ref{app:m3-through23}. The completed search excludes all uncolorable candidates by exact geometric conditions. This establishes the bound of 24 within the present proof.

It remains to exclude $n=24$. For $\Delta\leq5$, a ray lies in at most two complete contexts. The \emph{triangle skeleton} has one vertex per ray and retains exactly the edges that belong to triangles. We enumerate these skeletons using their dual graphs, in which each triangle is a vertex and each ray shared by two triangles is an edge. Completing each skeleton reduces the question to finding extra edges that destroy every stable transversal of its triangles. Appendix~\ref{app:m3-low24} gives the census and the checks of the coloring and unsatisfiability certificates.

For $\Delta\geq6$, closed-neighborhood deletion gives a residual graph of order $k=23-\Delta$. The search uses the elementary upper bound from Lemma~\ref{lem:m3-structure}, so it covers $6\leq\Delta\leq11$, including the degrees 10 and 11 already excluded by the sharper bound in Section~\ref{sec:degree-three}. We enumerate the residual graphs and reconstruct the deleted neighborhood subject to the hereditary orthogonality constraints. The remaining uncolorable graphs are excluded by exact geometry. Appendix~\ref{app:m3-high24} gives the coverage and certificate checks. The two degree ranges cover all vertex-minimal 24-ray KS candidates allowed by Lemma~\ref{lem:m3-structure}, completing the proof.
\end{proof}

Li et al.\ had already shown that a KS proof in $\C^3$ requires at least $24$ rays~\cite{LiBrightGanesh2024}, and Theorem~\ref{thm:dimension-three} raises this lower bound to $25$. For the upper bound, the $31$-ray construction of Conway and Kochen in $\R^3$ also gives a KS proof in $\C^3$~\cite{Peres1993,TrandafirCabello2025}. Thus $25\leq m_3\leq31$. Closing this gap by extending the same search would require substantially more computational resources. At order $24$, the high-degree case alone involves more than six billion residual graph inputs, as detailed in Appendix~\ref{app:m3-high24}.

\section{The Peres Conjecture over the Complex Field}
\label{sec:peres}

The preliminary bounds from Section~\ref{sec:degree} leave the 17-ray case in $\C^4$ as the only remaining case of the Peres conjecture. The two possible ten-ray GHZ residuals in $\C^4$, $H_3$ and $H_4$, constrain how the four-ray contexts can be completed.

\subsection{Excluding 17 Rays in Dimension Four}
\label{sec:peres-proof}

\begin{theorem}[Peres conjecture]
\label{thm:peres}
For every $d\geq3$, a KS proof over $\C^d$ contains at least $18$ rays. The bound is attained by CEG18 in dimension four.
\end{theorem}

\begin{proof}
Corollary~\ref{cor:preliminary} gives $m_3\geq19$, and Appendix~\ref{app:lower-bounds} proves $m_5\geq19$. For $d\geq6$, Lemmas~\ref{lem:cek} and~\ref{lem:cnd-degree} give $m_d\geq\lfloor3d/2\rfloor+11\geq20$. Thus only dimension four can attain the 18-ray bound. By Corollary~\ref{cor:preliminary}, it remains to exclude a 17-ray KS proof in $\C^4$.

Suppose such a proof exists and take a vertex-minimal KS graph $G$ with 17 vertices. Let $v$ have maximum degree. Lemmas~\ref{lem:cek} and~\ref{lem:cnd-degree} force $\Delta(G)=6$, so $G\ominus v$ has ten vertices. By Lemma~\ref{lem:cnd}, the residual is a GHZ proof on those ten rays. Appendix~\ref{app:gram} shows that the ten remaining rays have the orthogonality graph of $H_3$ or $H_4$. Under the same relabeling, each triple used below is inherited from a complete four-ray basis of the original set. The third ten-ray case, $H_5$, requires at least six dimensions by Proposition~\ref{prop:tenray}.

By construction, every selected three-ray context $S$ is inherited from a complete context avoiding $v$. Its completion set $Q_S$ consists of one vertex in $N_G(v)$. The corresponding ray $|q_S\rangle$ is orthogonal to every ray in $S$ and to the proof state $|r_v\rangle$. In $H_4$, Eq.~\eqref{eq:span-h4} makes the ray completing $\ctx{157}$ orthogonal to six residual rays. Counting also $v$, its degree is at least seven. In $H_3$, Eq.~\eqref{eq:span-h3} makes the ray completing $\ctx{157}$ orthogonal to five residual rays. It is also orthogonal to $|r_v\rangle$ and, by Eq.~\eqref{eq:complement-h3}, to the distinct ray completing $\ctx{25A}$. Its degree is again at least seven. Both cases contradict $\Delta(G)=6$.

Thus, no 17-ray KS proof exists in $\C^4$. The CEG18 construction gives an 18-ray realization~\cite{CabelloEtAl1996}, completing the proof.
\end{proof}

\subsection{The Uniqueness of CEG18}
\label{sec:uniqueness}
Since every 18-ray KS proof occurs in dimension four, it remains to show that all such proofs are equivalent to CEG18 up to relabeling and a global unitary transformation.
In a $4$-dimensional 18-ray KS proof, the corresponding value assignment must select exactly one ray in each complete context  and at most one ray from any orthogonal pair. To isolate the orthogonality relations needed for the contradiction, we keep the 18 rays and drop an orthogonality relation whenever the remaining constraints still rule out an assignment.
When this operation leaves a context incomplete in the reduced graph, we also drop the requirement that exactly one of its four rays be assigned value $1$. Write $G$ for the original orthogonality graph and $H\subseteq G$ for the spanning graph obtained when every remaining edge is essential to the contradiction. We call $H$ \emph{relation-minimal}.
The four-dimensional analogue of the triangle skeleton is the \emph{basic graph}, or context skeleton. For a graph $G$ of four-dimensional orthogonality constraints, its basic graph $\Bfour(G)$ retains all vertices of $G$ and precisely the edges belonging to complete four-ray contexts. Thus
\begin{equation}
 E(\Bfour(G))=\bigcup_{C\in\mathcal K_4(G)}\binom{C}{2},
 \label{eq:basic-graph}
\end{equation}
where ${\cal K}_4(G)$ is the set of all cliques in $G$ with four vertices.

The original 18 distinct rays realize the edges of $H$ and of $\Bfour(H)$.
We recap basic facts for the minimal $4$-dimensional KS proof with $18$ rays. These facts are then used as constraints to select candidate context skeletons for KS proofs.
Either graph may leave out pairs of rays that are orthogonal in the realization, so these representations are allowed to be nonfaithful. A retained complete context already spans $\C^4$, so the Gram rank of the inherited realization is four.
Every ray must appear in at least one of the complete bases retained in $H$. The argument is as follows. Removing a ray that belongs to none of these bases would leave the contradiction intact, since setting its value to zero extends any assignment of the other rays. Restoring all the actual orthogonalities and complete bases of the remaining 17 rays would then give a KS proof, contrary to Theorem~\ref{thm:peres}. Thus the four-ray bases cover all 18 vertices of the skeleton.

Besides, the degree bound allows at most seven orthogonal partners per ray. In $\C^4$, five rays cannot be mutually orthogonal, and three shared rays fix the fourth ray of a complete context, so distinct bases cannot share three rays. We use these constraints and the $13$ local geometric obstructions in Appendix~\ref{app:basic-search} to generate the 18-ray context skeletons up to relabeling. The resulting catalog contains 14,826 candidates.

Starting from each skeleton, we consider additional orthogonality relations while keeping the complete contexts fixed. The edges of $H$ outside $\Bfour(H)$ preserve this family of complete contexts as they are added. If an assignment still gives exactly one ray value $1$ in each retained basis and respects all orthogonal pairs at this step, it can only be ruled out by requiring two rays that it assigns value $1$ to be orthogonal. Branching over such pairs therefore covers every extension that could be a KS graph. At a ray with seven orthogonal partners, the ten-ray GHZ classification constrains the possible residuals. The completeness of the four-ray bases also gives exact weighted Lov\'asz tests. Appendix~\ref{app:basic-search} describes the search using these techniques and gives its certificates.

\begin{figure}[t]
\centering
\includegraphics[width=0.58\columnwidth]{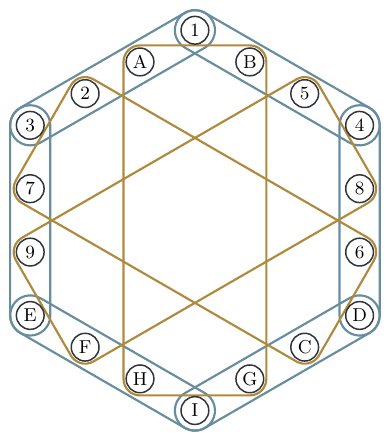}
\caption{The nine complete four-ray measurements in the surviving relation-minimal basic graph of CEG18.}
\label{fig:ceg-skeleton}
\end{figure}

\begin{theorem}
\label{thm:ceg-unique}
Every 18-ray KS proof over $\C^4$ is equivalent to CEG18 up to relabeling and a global unitary transformation.
\end{theorem}

\begin{proof}
For any 18-ray KS proof, choose a relation-minimal spanning subgraph as above. The search leaves one candidate up to relabeling. It consists of the nine complete measurements in Figure~\ref{fig:ceg-skeleton}, which impose 54 pairwise orthogonality relations. Yu and Oh showed that these relations determine the rays in $\C^4$ up to a global unitary transformation~\cite{YuOh2011}. The rigidity of the full CEG18 orthogonality graph also underlies the certification of its observables by Xu et al.~\cite{XuSahaBhartiCabello2024}. In that realization, nine additional pairs are orthogonal, as the coordinates in Appendix~\ref{app:audit} confirm. The resulting 63-edge graph is the full CEG18 orthogonality graph. Hence every 18-ray KS proof in $\C^4$ is equivalent to CEG18 up to relabeling and a global unitary transformation.
\end{proof}

The proof of Theorem~\ref{thm:peres} shows that every 18-ray KS proof occurs in dimension four. Theorem~\ref{thm:ceg-unique} therefore identifies CEG18 as the unique equality case of the Peres conjecture up to relabeling and a global unitary transformation.
Figure~\ref{fig:ceg18-cnd-h4} shows that taking the highlighted CEG18 ray as the proof state and deleting its closed neighborhood yields an $H_4$ GHZ proof.

\section{The Minimum in Dimension Six}
\label{sec:m6}

The LBPC21 construction gives a six-dimensional KS proof with 21 rays~\cite{LisonekEtAl2014}. We prove that 21 rays are necessary and that every proof attaining this minimum is equivalent to LBPC21.
In dimension six, the degree bounds already give $m_6\geq20$. To decide whether 20 rays suffice, we apply the ten-ray classification once more. The relevant constraint is how many neighbors of the deleted vertex are needed to complete the residual contexts.

\subsection{Excluding 20 Rays in Dimension Six}

Let $G$ be a vertex-minimal KS graph and let $v$ be a vertex of maximum degree. For each of two residual contexts $A$ and $B$, fix a complete context from which it is inherited. A ray shared by the completion sets $Q_A$ and $Q_B$ must be orthogonal to both residual contexts.

\begin{lemma}
\label{lem:completion-packing}
Let $A$ and $B$ be two residual contexts such that $\Span(A\cup B)$ contains all ten residual rays. If $\Delta(G)\leq10$, then $Q_A\cap Q_B=\varnothing$.
\end{lemma}

\begin{proof}
A ray that completes both $A$ and $B$ is orthogonal to their joint span, so it is orthogonal to all ten residual rays. It is also orthogonal to the proof state $|r_v\rangle$ by construction, since it is a neighbor of $v$. The corresponding vertex would therefore have degree at least eleven, contrary to $\Delta(G)\leq10$.
\end{proof}

\begin{theorem}
\label{thm:m6}
The minimum size of a KS proof over $\C^6$ is $21$ rays.
\end{theorem}

\begin{proof}
Suppose that a 20-ray KS proof exists and let $G$ be its orthogonality graph. The preliminary lower bound makes $G$ vertex-minimal. Lemmas~\ref{lem:cek} and~\ref{lem:cnd-degree} give
\[
 9=\left\lfloor\frac{3\cdot6}{2}\right\rfloor
 \leq\Delta(G)\leq20-11=9.
\]
Take the ray $|r_v\rangle$ at a degree-nine vertex as the proof state. Deleting it and its nine orthogonal partners leaves ten rays, which give a GHZ proof by Lemma~\ref{lem:cnd}. The ten-ray classification in Appendix~\ref{app:gram} shows that the orthogonality relations among these rays and a subfamily of inherited contexts sufficient for the GHZ contradiction are those of $H_3$, $H_4$, or $H_5$, up to relabeling.

In $H_3$, the four rays of the context $\ctx{268A}$ span all ten residual rays, as shown in Appendix~\ref{app:ghz-geometry}. Two more rays are needed to complete this context to a complete context with six rays. Each must be orthogonal to all ten residual rays and to the proof state, giving degree at least eleven and contradicting the bound of nine.

Of the six three-ray contexts in $H_4$, consider the five in $\mathcal T_4=\{\ctx{157},\ctx{149},\ctx{379},\ctx{36A},\ctx{48A}\}$. Each needs three completion rays, and any two of these five contexts together span all ten residual rays, as detailed in Appendix~\ref{app:ghz-geometry}. By Lemma~\ref{lem:completion-packing}, their completion sets are pairwise disjoint, so the five bases require fifteen distinct neighbors of $v$. In $H_5$, the five contexts each contain four rays, and any two contexts again span the residual. Their pairwise disjoint completion sets need two rays each, for a total of ten distinct neighbors of $v$. Both counts exceed the nine neighbors available.

Thus, all three cases are excluded, giving $m_6\geq21$. The 21-ray construction of Lison\v{e}k et al.\ attains this bound~\cite{LisonekEtAl2014}.
\end{proof}

\subsection{The Uniqueness of LBPC21}
\label{sec:lbpc-uniqueness}

By Theorem~\ref{thm:m6}, a 21-ray KS proof in $\C^6$ is vertex-minimal. Every ray therefore belongs to a complete six-ray basis by Lemma~\ref{lem:vertex-minimal-support}, and each ray has at most ten orthogonal partners by Lemma~\ref{lem:cnd-degree}. As in the CEG18 search, the pairs of rays that occur together in a complete context form the edges of the basic graph. We consider additional orthogonal pairs while keeping the complete contexts fixed. A stable transversal of the six-ray bases in a candidate graph gives an NCHV assignment on that graph. To exclude that assignment, an extension preserving the bases must add an edge between two rays of the transversal. We branch over these pairs. Any 21-ray KS graph extending the basic graph must contain at least one such edge at each step. Following those edges leads to a \emph{terminal graph}, where all assignments have been ruled out, on the same set of vertices.
A terminal graph may still contain edges whose deletion preserves the contradiction. Applying the edge-deletion rule of Section~\ref{sec:uniqueness} until every retained edge is essential gives a relation-minimal spanning subgraph.

To determine which terminal graphs can be realized by 21 distinct rays in $\C^6$, we use the projector identity for a complete context. For each six-ray basis $B$, its ray projectors $P_k$ sum to the identity, $\sum_{k\in B}P_k=I$. Multiplying this identity by $P_i$ or $P_iP_j$ and taking traces gives relations among the squared overlaps $|\langle r_i|r_j\rangle|^2=\operatorname{Tr}(P_iP_j)$ and the real parts of $\operatorname{Tr}(P_iP_jP_k)$. The geometric tests use the orthogonalities required by the terminal graph and allow further orthogonal pairs in a realization. Exact certificates exclude every terminal graph except the line graph $L(K_7)$ of the complete graph $K_7$ on seven vertices. Appendix~\ref{app:lbpc} gives the search and its certificates.

\begin{theorem}
\label{thm:lbpc-unique}
Every 21-ray KS proof over $\C^6$ is equivalent to LBPC21 up to relabeling and a global unitary transformation.
\end{theorem}

\begin{proof}
Let $G$ be the full orthogonality graph of a 21-ray KS proof. It must contain the surviving terminal $L(K_7)$ as a spanning subgraph. In that graph, rays are labeled by the edges of $K_7$, and two rays are required to be orthogonal when their labels share a vertex. This already gives each ray ten orthogonal partners, saturating the degree bound. Hence no more edges can be added, and $G=L(K_7)$ up to relabeling.

The six edges incident with a vertex $a$ of $K_7$ label the rays of the complete context indexed by $a$. The label $ab$ denotes the edge $\{a,b\}$ of $K_7$ and identifies the ray shared by contexts $a$ and $b$. Choose $|r_{67}\rangle$, the ray shared by contexts $6$ and $7$, as the proof state. Of the other twenty rays, the ten labeled by edges among vertices $1,\ldots,5$ are the ones with nonzero probability in this state. Deleting the closed neighborhood of $67$ leaves four rays from the basis at each of these five vertices, giving the five residual contexts of $H_5$ shown in Figure~\ref{fig:lbpc21-cnd-h5} in the appendix. In each residual context, the projectors applied to the proof state sum to that state. These sums and the orthogonalities fix the Gram matrix of the projected event vectors, which has rank six. Thus the ten residual rays and the proof state are fixed up to a global unitary transformation.

To recover the other ten rays, complete the four-ray context at each vertex $a\in\{1,\ldots,5\}$ to its original basis. The two missing rays, labeled $a6$ and $a7$, form an orthogonal pair in the two-dimensional complement of the context span. In particular, the basis at vertex $6$ contains the proof state and one ray from each of the five pairs. Appendix~\ref{app:lbpc-geometry} determines the two possible selections for such a basis. They exchange the two rays in each pair and therefore give the same unordered set of 21 rays. The existing LBPC21 construction realizes this set~\cite{LisonekEtAl2014}, so it represents the unique unitary class.
\end{proof}

\section{Conclusion and Discussion}
\label{sec:conclusion}

The classification of ten-ray GHZ proofs shows that completing the remaining contexts of a 17-ray KS proof would violate the maximum-degree bound in $\C^4$. This completes the proof of the Peres conjecture over the complex field. Attaining the global minimum of 18 rays fixes both the dimension and the ray configuration, since every 18-ray KS proof is equivalent to CEG18 in $\C^4$. In $\C^6$, the minimum of 21 rays likewise singles out LBPC21. In both cases the rays are determined up to relabeling and a global unitary transformation. In $\C^3$, our lower bound of 25 rays improves on the previous bound of 24~\cite{LiBrightGanesh2024}.

The main technique used in this work is the reduction from KS proof to a GHZ proof. When one ray of a KS proof is used as the state, every ray orthogonal to it has zero probability. Removing those rays and the chosen ray leaves a GHZ proof~\cite{XuChenGuehne2020}, so choosing a ray with many orthogonal partners gives a GHZ proof on fewer rays. For a hypothetical 17-ray KS proof in $\C^4$ or a 20-ray proof in $\C^6$, a ray of maximum degree leaves exactly ten rays. The ten-ray classification determines the possible spans of their contexts. In each case, completing those contexts to the original complete contexts would give some ray more orthogonal partners than the degree bound permits. For the uniqueness proofs, the graph representation lets us enumerate patterns of complete contexts and orthogonal pairs of rays before choosing coordinates. Exact geometric tests leave one realizable pattern in each dimension, and its orthogonality relations determine the rays.

The exact minima in dimensions three and five remain open. In $\C^3$, the 31-ray construction of Conway and Kochen~\cite{Peres1993,TrandafirCabello2025} gives the upper bound in $25\leq m_3\leq31$. Extending the same enumeration would be costly, since the high-degree case at 24 rays alone involved more than six billion residual graph inputs, as detailed in Appendix~\ref{app:m3-high24}. One way to organize a larger search is to start from arrangements of complete bases, as Li and Ganesh did in obtaining the lower bound of 25 for real rays~\cite{LiGanesh2026}. For complex rays, the GHZ bound $g_3\geq14$ gives $\Delta\leq n-15$ by Eq.~\eqref{eq:cnd-degree-by-dimension}. A search could impose this degree bound as the orthogonal triples are generated and discard partial arrangements as soon as their orthogonalities violate a projector identity valid over the complex field.

In $\C^5$, Cabello, Estebaranz, and Garc\'ia-Alcaine gave a 29-ray KS proof~\cite{CabelloEtAl2005}. Pavi\v{c}i\'c and Waegell also exhibited a 29-ray proof~\cite{PavicicWaegell2024}. Together with our lower bound, this gives $19\leq m_5\leq29$. For a hypothetical 19-ray proof, the degree bounds give seven or eight orthogonal partners for a ray of maximum degree. Eight partners leave ten residual rays, and the completion argument in Appendix~\ref{app:lower-bounds} excludes this case. With seven partners, the question is whether the contexts of the eleven-ray GHZ proof can be completed to five-ray measurement bases using only those seven rays. A complementary way to settle either minimum would be to construct a KS proof attaining the lower bound, with 25 rays in $\C^3$ or 19 rays in $\C^5$.

\par\medskip
\begingroup
\small
\setlength{\parskip}{5pt}
\setlength{\parindent}{0pt}
\setlength{\emergencystretch}{1.5em}
\textbf{Author contributions.} Z.P.X. conceived and initiated the research project and wrote the manuscript. D.Z.B. and F.L.W. developed the proofs and performed the calculations.

\textbf{Funding.} Z.P.X. is supported by the National Natural Science Foundation of China (Grant Nos.~12305007 and 12675010) and the Anhui Provincial Natural Science Foundation (Grant Nos.~2308085QA29 and 2508085Y003).

\textbf{Data availability.} The repository at \url{https://github.com/a3yz4hm/complete-proof-peres-conjecture} contains code and exact certificates for the ten-ray GHZ classification and the CEG18 and LBPC21 results. It includes the complete computational package for the three-dimensional GHZ bound $g_3\geq14$ and the earlier KS verification files for $m_3\geq19$. For $m_3\geq25$, it provides search specifications, census totals, and criteria for checking certificates. Readers may contact the corresponding author to obtain the full $m_3\geq25$ search archive, which is distributed separately because of its size.

\textbf{Acknowledgments.} We thank Adán Cabello and Otfried Gühne for inspiring discussions and suggestions.
AI-assisted tools were used in this work for code development, manuscript polishing and reference checking.
The authors reviewed and edited the AI-assisted material and take full responsibility for the content of this article.

\textbf{Conflicts of interest.} The authors declare no conflicts of interest. The funders had no role in the design of the study, the collection, analysis or interpretation of the data, the preparation of the manuscript, or the decision to publish the results.

\par\endgroup

\clearpage
\appendix
% Appendix labels follow the manuscript's A1, A2, ... convention.
\counterwithin{equation}{section}
\counterwithin{figure}{section}
\counterwithin{table}{section}
\counterwithin{lemma}{section}
\counterwithin{proposition}{section}
\renewcommand{\theequation}{\thesection\arabic{equation}}
\renewcommand{\thefigure}{\thesection\arabic{figure}}
\renewcommand{\thetable}{\thesection\arabic{table}}
\renewcommand{\thelemma}{\thesection\arabic{lemma}}
\renewcommand{\theproposition}{\thesection\arabic{proposition}}

\section{Classification and Bounds for GHZ Proofs}
\label{app:ghz-search}

\subsection{Exhaustive Enumeration of Graphs and Context Families}
\label{app:ghz-enumeration}

In a ten-ray GHZ proof, the proof state lies in the span of every selected context, and no stable set meets all of those contexts. We first enumerate the ten-vertex graphs and context families with no stable transversal. For each candidate, we then reconstruct the projected event vectors to test whether such a unit state exists. Distinct vertices must represent distinct rays. An edge requires orthogonality, and a nonedge leaves the inner product unrestricted. Any dimension is allowed.
{Since ten rays attain the general lower bound, we can use minimality to restrict the choice of contexts.}

\begin{lemma}
\label{lem:ghz-irredundant}
Every event of a minimum-order GHZ proof has positive probability in the proof state. The selected contexts are maximal cliques and cover all vertices. They contain an uncolorable subfamily that covers all vertices and becomes colorable when any one of its contexts is removed.
\end{lemma}
\begin{proof}
Suppose $P_u|\psi\rangle=0$. Deleting $u$ from the graph and from each selected context preserves the sum of the event probabilities in each context, which is one. Any assignment on the remaining events would extend to the original proof by setting $f(u)=0$. The remaining events would therefore give a smaller GHZ proof. The same argument applies to a vertex outside all selected contexts, since it could be assigned zero. Thus every event has positive probability and belongs to a selected context.

If a selected context $C$ were not a maximal clique, some further ray would be orthogonal to $\Span(C)$ and hence to $|\psi\rangle$, contrary to positivity. Now choose an inclusion-minimal uncolorable subfamily of the selected contexts. It still gives a GHZ proof on the same events, so the deletion argument shows that it covers every vertex.
\end{proof}

{The requirement that the selected contexts cover all vertices also restricts the graph.}

\begin{lemma}
\label{lem:ghz-min-support}
The constraint graph of a minimum-order GHZ proof is connected and has minimum degree at least two.
\end{lemma}
\begin{proof}
If the graph were disconnected, at least one component would be uncolorable. Its rays and the same proof state would give a smaller GHZ proof. Now suppose that $u$ has a unique neighbor $w$. The selected contexts are maximal cliques and cover all vertices, so $\{u,w\}$ is the only one containing $u$. Delete $u$ and drop the equation for this pair. Any assignment on the remaining graph would extend to the pair by setting $f(u)=1-f(w)$. The remaining contexts are therefore uncolorable, again giving a smaller GHZ proof.
\end{proof}

{We obtain an upper bound on the degree by considering the nonneighbors of a vertex.}
\begin{lemma}
\label{lem:nonneighbor-transversal}
For $u\in V(G)$, denote the set of vertices outside its closed neighborhood by $R_u=V(G)\setminus N_G[u]$. If $R_u$ is stable, then $\{u\}\cup R_u$ is a stable transversal of all maximal cliques.
\end{lemma}
\begin{proof}
A maximal clique avoiding $u$ contains a nonneighbor of $u$, since otherwise the clique could be enlarged by adding $u$. Every maximal clique therefore meets $\{u\}\cup R_u$, which is stable by hypothesis.
\end{proof}

On ten vertices, Lemma~\ref{lem:nonneighbor-transversal} rules out a vertex of degree eight or nine. A vertex of degree seven has two nonneighbors, which must be adjacent.
{For each remaining graph, we must decide which maximal cliques to select as contexts.}

\begin{lemma}
\label{lem:admissible-contexts}
A family $\mathcal A$ of maximal cliques covering $V(G)$ is uncolorable precisely when every maximal stable set of $G$ misses at least one member of $\mathcal A$.
\end{lemma}
\begin{proof}
A coloring exists exactly when some stable set meets every selected clique. Extending this set to a maximal stable set preserves that property.
\end{proof}

Using \textsc{nauty} 2.9.3~\cite{McKayPiperno2014}, we obtain $3{,}808{,}699$ connected ten-vertex graphs up to isomorphism with minimum degree at least two and maximum degree at most six. For maximum degree seven, we enumerate all $3{,}974{,}406$ connected graphs with the same minimum-degree bound before testing whether the two nonneighbors of each degree-seven vertex are adjacent.

For each remaining graph, we enumerate its maximal cliques and maximal stable sets. The selected cliques must cover every vertex, and for each maximal stable set at least one selected clique must be disjoint from it. We impose these requirements one at a time. At each step we keep only the inclusion-minimal families satisfying the requirements so far, since adding cliques preserves each requirement already met. This gives the families minimal under both conditions together. By Lemma~\ref{lem:ghz-irredundant}, every ten-ray GHZ proof contains at least one of the families obtained in this way.

\subsection{Exact Classification and Uniqueness}
\label{app:gram}

For each uncolorable pair $(G,\mathcal A)$ in Appendix~\ref{app:ghz-enumeration}, we ask whether ten distinct rays admit a common unit proof state in the span of every selected context. We allow any dimension and allow rays at nonadjacent vertices to be orthogonal. For each realizable pair, the Gram matrix is unique. It determines the rays and the proof state up to unitary equivalence, gives the minimum dimension, and identifies every orthogonal pair.

\subsubsection{Realizability from the Gram Matrix}

Projecting the proof state $|\psi\rangle$ onto ray $j$ gives the event vector $|y_j\rangle=P_j|\psi\rangle$. Denote the Hermitian Gram matrix of $|y_1\rangle,\ldots,|y_{10}\rangle,|\psi\rangle$ by $\mathcal G$. The first ten diagonal entries give the event probabilities, $\mathcal G_{ii}=\langle y_i|y_i\rangle$. The rays in a selected context $C$ are mutually orthogonal, so $|\psi\rangle\in\Span(C)$ implies $\sum_{i\in C}|y_i\rangle=|\psi\rangle$. This identity, the orthogonality of adjacent rays, the projector identity $P_i^2=P_i$, and the normalization of the state give
\begin{align}
 \mathcal G_{ij}&=0 &&((i,j)\in E(G)),\label{eq:gram-edge}\\
 \mathcal G_{i,11}&=\mathcal G_{ii} &&(i=1,\ldots,10),\label{eq:gram-proj}\\
 \sum_{i\in C}\mathcal G_{ki}&=\mathcal G_{k,11}
 &&(C\in\mathcal A,\ k=1,\ldots,11),\label{eq:gram-context}\\
 \mathcal G_{11,11}&=1.\label{eq:gram-normal}
\end{align}

A pair is realizable exactly when these equations have a positive semidefinite (PSD) solution satisfying
\[
 \mathcal G_{ii}>0\quad(1\leq i\leq10),\qquad
 \mathcal G_{ii}\mathcal G_{jj}-|\mathcal G_{ij}|^2>0\quad(1\leq i<j\leq10).
\]

Lemma~\ref{lem:ghz-irredundant} gives the strict diagonal inequalities. The strict inequalities on the two-by-two minors ensure that no two event vectors are proportional. Conversely, factor a solution satisfying these conditions as $\mathcal G=V^\dagger V$. Normalizing each event column gives a unit representative of its ray.
{We can use positivity and the context sums to exclude two contexts that differ in just one ray.}

\begin{lemma}
\label{lem:context-collision}
If $Q\cup\{a\}$ and $Q\cup\{b\}$ are selected contexts and $a,b\notin Q$ represent distinct rays, then both events have probability zero in the proof state.
\end{lemma}
\begin{proof}
Subtracting the vector sums for the two contexts gives $|y_a\rangle=|y_b\rangle$. The two events therefore have the same probability. If it were positive, their common projected vector would span both rays. Since the rays are distinct, both probabilities must be zero.
\end{proof}

\subsubsection{Exact Exclusions and the Five Realizable Pairs}

{We first test for the existence of a realization without fixing its dimension.}

\begin{lemma}
\label{lem:real-part}
When the rank is unrestricted, a feasible complex Gram matrix exists if and only if there is a feasible real Gram matrix.
\end{lemma}
\begin{proof}
If $\mathcal G$ is feasible, its real part $S=\operatorname{Re}\mathcal G$ has the same diagonal and satisfies the same real affine equations. For every real vector $x$, $x^{\mathsf T}Sx=x^\dagger\mathcal Gx\geq0$. The strict inequalities on the minors also hold because $S_{ij}^2\leq|\mathcal G_{ij}|^2$. Conversely, every feasible real matrix is a feasible complex matrix.
\end{proof}

Exact Gaussian elimination over the rationals in Eqs.~\eqref{eq:gram-edge}--\eqref{eq:gram-normal} gives one of three outcomes. The equations are inconsistent, they determine a single real matrix to test, or they give a family $S(t)=S_0+\sum_{\alpha=1}^q t_\alpha B_\alpha$ with rational symmetric coefficients and $t\in\R^q$. In the last case, a single matrix $Z\succeq0$ excludes the whole family if $\operatorname{Tr}(ZS(t))<0$ for every $t$. Indeed, the trace of the product of two PSD matrices is nonnegative.

To construct $Z$, assign to each event a weight equal to the number of selected contexts that contain it. Denote the vector of weights by $w=(w_1,\ldots,w_{10})^{\mathsf T}$ and set $W=\operatorname{diag}(w)$ and $m=|\mathcal A|$. Every event belongs to a selected context, so $w_j>0$. For each $t$, the matrix has the block form
\[
 S(t)=\begin{pmatrix} S_{\rm ev} & p \\ p^{\mathsf T} & 1 \end{pmatrix},
 \qquad S_{\rm ev}=\bigl(S_{ij}(t)\bigr)_{1\leq i,j\leq 10},
\]
where $p_i=S_{i,11}(t)=S_{ii}(t)$ by Eq.~\eqref{eq:gram-proj}. Summing Eq.~\eqref{eq:gram-context} over all selected contexts gives
\[
 S_{\rm ev}w=mp,\qquad w^{\mathsf T}p=m,\qquad w^{\mathsf T}S_{\rm ev}w=m^2.
\]
Denote the all-ones matrix by $J$ and the standard basis vectors indexed by the events by $|i\rangle$. We seek rational $\tau<m$ and rational edge coefficients $z_{ij}$ such that
\begin{equation}
 M=\tau W^{-1}
 +\sum_{(i,j)\in E(G)}z_{ij}(|i\rangle\langle j|+|j\rangle\langle i|)-J\succ0.
 \label{eq:affine-certificate-matrix}
\end{equation}

Then $Z=\operatorname{diag}(WMW,0)\succeq0$. The edge entries of $S_{\rm ev}$ vanish, so for every $t$,
\[
 \operatorname{Tr}(ZS(t))
 =\tau\sum_iw_iS_{ii}-w^{\mathsf T}S_{\rm ev}w
 =m(\tau-m)<0.
\]
We first use a numerical semidefinite program to minimize $\tau$ subject to $M\succeq0$. We round the edge coefficients to rationals and choose a rational $\tau$ above the numerical value and below $m$. To exclude the family, we check the factorization $M=L_{\rm c}D_{\rm c}L_{\rm c}^{\mathsf T}$ in exact arithmetic, with $L_{\rm c}$ unit lower triangular and $D_{\rm c}$ diagonal with positive entries. For related methods of obtaining exact certificates from numerical solutions of semidefinite programs, see Refs.~\cite{PeyrlParrilo2008,DostertDeLaatMoustrou2021}.

For each ten-vertex graph in Appendix~\ref{app:ghz-enumeration}, we test whether at least one of its candidate context families admits a realization. Exactly five graphs do, and each has maximum degree at most six. We denote them by $H_1,\ldots,H_5$.

On each of these five graphs we now consider every inclusion-minimal family that covers the vertices and has no stable transversal. There are $1,4,2,6,248$ such families on $H_1,\ldots,H_5$, respectively. Of the 261 real Gram systems, 124 are inconsistent and 112 determine a single matrix that fails to be PSD.

For each of the 20 systems with free parameters, there is a rational vector $v$ such that $v^{\mathsf T}B_\alpha v=0$ for every $\alpha$ and $v^{\mathsf T}S_0v<0$. Thus $v^{\mathsf T}S(t)v=v^{\mathsf T}S_0v<0$ for every $t$, which rules out a PSD solution throughout the family. One realizable minimal context family remains on each of $H_1,\ldots,H_5$. Table~\ref{tab:ghz-templates} gives the five families.

\begin{table}[htbp]
\caption{The five realizable ten-ray graph--context pairs. The graphs are given in graph6 notation. The contexts follow the graph6 vertex order, with $A$ denoting vertex ten. The columns $e$ and $c$ give the numbers of imposed edges and selected contexts.}
\label{tab:ghz-templates}
\centering
\small
\begin{tabular}{@{}cclcc@{}}
\toprule
Graph & graph6 & \multicolumn{1}{c}{Context family} & $e$ & $c$\\
\midrule
$H_1$&\code{ICpdQiqZ?}&
$\ctx{157},\ctx{48},\ctx{268},\ctx{149},\ctx{379},\ctx{25A},\ctx{36A}$
&19&7\\
$H_2$&\code{ICpdQiq\string^?}&
$\ctx{157},\ctx{48},\ctx{268},\ctx{149},\ctx{379},\ctx{25A},\ctx{36A}$
&20&7\\
$H_3$&\code{ICpdQiq\string^O}&
$\ctx{157},\ctx{149},\ctx{379},\ctx{25A},\ctx{36A},\ctx{48A},\ctx{268A}$
&21&7\\
$H_4$&\code{ICpdQjqNO}&
$\ctx{25},\ctx{157},\ctx{268},\ctx{149},\ctx{379},\ctx{36A},\ctx{48A}$
&21&7\\
$H_5$&\code{IUZurzmmo}&
$\ctx{2468},\ctx{1369},\ctx{2579},\ctx{147A},\ctx{358A}$
&30&5\\
\bottomrule
\end{tabular}
\end{table}

\subsubsection{Complex Uniqueness, Minimum Dimension and Faithfulness}

{For each of the five pairs, we still have to determine whether the imaginary part of the Gram matrix can vary.}
Lemma~\ref{lem:real-part} suffices to test existence over $\R$. To determine uniqueness and rank over $\C$, we consider the Hermitian Gram matrix $\mathcal G=S+\mathrm{i}K$, where $S$ is real symmetric and $K$ is real skew-symmetric. For the pair with graph $H_\ell$, denote the coefficient matrices of the real and imaginary parts of Eqs.~\eqref{eq:gram-edge}--\eqref{eq:gram-normal} by $M_\ell^+$ and $M_\ell^-$, respectively. The two systems have 66 and 55 unknowns. Exact elimination gives
\begin{equation}
 \rank_{\Q}M_\ell^+=66,\qquad \rank_{\Q}M_\ell^-=55 .
 \label{eq:gram-system-ranks}
\end{equation}
For each of the five graphs, $M_\ell^-$ has a nonzero minor of order 55. The homogeneous imaginary equations therefore force $K=0$, and the real equations determine $S$ uniquely. The resulting Hermitian Gram matrix determines the projected event vectors and the proof state up to a unitary transformation between their spans. Each projected vector is nonzero, so normalizing it recovers the labeled ray.

Denote by $X_\ell$ the matrix whose columns are the projected event vectors in the order $\ctx{123456789A}$. For each of the five pairs, the rational arrays $A_\ell,b_\ell$ and the invertible diagonal matrix $D_\ell$ below give a factorization of the Gram matrix. The event vectors and the proof state are given by
\begin{equation}
 X_\ell=D_\ell A_\ell,\qquad |\psi_\ell\rangle=D_\ell b_\ell.
 \label{eq:factor-form}
\end{equation}

For $H_1$ and $H_2$,
\begin{equation}
\begin{gathered}
D_1=D_2=\operatorname{diag}\!\left(
 \frac14,\frac1{4\sqrt3},\frac1{2\sqrt6},\frac1{2\sqrt2}\right),
\qquad b_1=b_2=(2,2,2,2)^{\mathsf T},\\
A_1=A_2=
\begin{pmatrix}
2&1&2&0&0&-1&0&2&0&1\\
0&3&2&4&0&1&2&-2&-2&-1\\
0&0&2&1&3&1&-1&1&1&-1\\
0&0&0&1&1&1&1&1&1&1
\end{pmatrix}.
\end{gathered}
\label{eq:factor-h12}
\end{equation}
For $H_3$,
\begin{equation}
\begin{gathered}
D_3=D_1,\qquad b_3=b_1,\\
A_3=
\begin{pmatrix}
2&1&2&0&0&-1&0&1&0&1\\
0&3&2&4&0&1&2&-1&-2&-1\\
0&0&2&1&3&1&-1&2&1&-1\\
0&0&0&1&1&1&1&0&1&1
\end{pmatrix}.
\end{gathered}
\label{eq:factor-h3}
\end{equation}
For $H_4$,
\begin{equation}
\begin{gathered}
D_4=\frac14I_4,\qquad b_4=(2,2,2,2)^{\mathsf T},\\
A_4=
\begin{pmatrix}
2&2&2&0&0&-1&0&1&0&1\\
0&2&0&2&0&1&2&-1&0&1\\
0&0&2&2&2&1&0&1&0&-1\\
0&0&0&0&2&1&0&1&2&1
\end{pmatrix}.
\end{gathered}
\label{eq:factor-h4}
\end{equation}
For $H_5$,
\begin{equation}
\begin{gathered}
D_5=\operatorname{diag}\!\left(
 \frac14,\frac1{4\sqrt3},\frac1{4\sqrt6},\frac1{4\sqrt{10}},
 \frac1{4\sqrt{10}},\frac{\sqrt6}{8}\right),\\
b_5=(2,2,4,4,2,2)^{\mathsf T},\\
A_5=
\begin{pmatrix}
2&1&0&0&1&0&0&1&0&0\\
0&3&2&0&-1&0&0&-1&0&2\\
0&0&4&3&1&0&3&1&0&-2\\
0&0&0&5&3&0&-3&-1&4&2\\
0&0&0&0&4&5&1&-3&-3&1\\
0&0&0&0&0&1&1&1&1&1
\end{pmatrix}.
\end{gathered}
\label{eq:factor-h5}
\end{equation}

For each selected context, the corresponding columns of $A_\ell$ sum to $b_\ell$. The inner products of the columns of $(A_\ell\mid b_\ell)$ with respect to $D_\ell^2$ satisfy the remaining Gram equations and the strict inequalities. Since the proof state lies in the span of the event vectors, the full Gram matrix has rank $\rank X_\ell=\rank A_\ell$. Row reduction gives
\begin{equation}
 (\rank X_1,\ldots,\rank X_5)=(4,4,4,4,6).
\end{equation}
The rank of the unique Gram matrix is a lower bound on the dimension of every realization. The factorizations above attain that bound in each case.

The off-diagonal zeros of $X_\ell^{\mathsf T}X_\ell$ identify all orthogonal pairs. In the realization of $H_1$, the additional orthogonal pairs are $\{4,A\}$ and $\{7,8\}$. In the realization of $H_2$, the only additional pair is $\{7,8\}$. Adding the corresponding edges and applying the relabeling
\[
 (1,2,3,4,5,6,7,8,9,A)\longmapsto(1,8,3,5,4,6,9,2,7,A)
\]
gives $H_4$ with its selected contexts in both cases. For $H_3,H_4,H_5$, the zeros correspond exactly to the imposed edges. Thus the faithful pairs, up to relabeling, are $H_3,H_4,H_5$, and their minimum dimensions are $4,4,6$, respectively.

\subsection{Spans of Residual Contexts and Their Orthogonal Complements}
\label{app:ghz-geometry}

{To complete a residual context, we need to know which other rays lie in its span.}
A ray that completes two residual contexts is orthogonal to the span of their union. Denote by $\Span_{H_\ell}(J)$ the span of the rays labeled by $J$. Normalizing a column preserves its span, and multiplication by the invertible matrix $D_\ell$ preserves rank. We can therefore find the dimension of each span from the corresponding columns of $A_\ell$.

In $H_4$, define the five triples
\begin{equation}
 \mathcal T_4=\{\ctx{157},\ctx{149},\ctx{379},\ctx{36A},\ctx{48A}\}.
\end{equation}
The columns of $A_4$ belonging to any two distinct triples in $\mathcal T_4$ together have rank four. Those two triples therefore span all ten residual rays. In $H_3$, the four columns $\ctx{268A}$ already have rank four and span all ten rays. In $H_5$, any two distinct selected contexts together have rank six and span all ten rays.

The exclusion in $\C^4$ uses the following identities for two three-dimensional spans. In each case the three rays on the left are mutually orthogonal. Including the remaining columns on the right leaves their rank equal to three.
\begin{align}
 \Span_{H_4}(\ctx{157})&=\Span_{H_4}(\ctx{125678}),\label{eq:span-h4}\\
 \Span_{H_3}(\ctx{157})&=\Span_{H_3}(\ctx{15678}).\label{eq:span-h3}
\end{align}
In the four-dimensional realization of $H_3$, denote by $|q_C\rangle$ a vector spanning the line orthogonal to $\Span_{H_3}(C)$ for $C=\ctx{157},\ctx{25A}$. Equation~\eqref{eq:factor-h3} gives the representatives $|q_{\ctx{157}}\rangle=D_3(0,-4,-1,1)^{\mathsf T}$ and $|q_{\ctx{25A}}\rangle=D_3(-2,2,-1,1)^{\mathsf T}$. These vectors satisfy
\begin{equation}
 \langle q_{\ctx{157}}|q_{\ctx{25A}}\rangle=0.
 \label{eq:complement-h3}
\end{equation}

\subsection{Excluding GHZ Proofs on at Most 13 Rays in Dimension Three}
\label{app:ghz-three}

{The classification excludes ten rays in $\C^3$. For the next three orders, we use the geometry of two-ray contexts.}
Suppose that a GHZ proof of minimum order in $\C^3$ has at most thirteen event rays. Its full orthogonality graph is connected and has minimum degree at least two. Two distinct rays have only one common orthogonal ray, so the graph contains no four-cycle. Each event has positive probability and belongs to a selected context. Enlarge the family of contexts by including every triangle, since each spans $\C^3$, and mark every orthogonal pair whose span contains $|\psi\rangle$. These additional contexts all satisfy the proof-state condition. An assignment on the enlarged family would also satisfy the original constraints.

For an event $a$, denote its probability by $p_a=\langle\psi|P_a|\psi\rangle$. In a marked pair $ab$, we have $p_a+p_b=1$. The ray $b$ is determined by the nonzero vector $(I-P_a)|\psi\rangle$, so the marked edges form a matching $M$. Every event belongs to a selected context. Hence $M$ covers each vertex outside the triangles. For a triangle $abc$, we have $p_a+p_b=1-p_c<1$, so none of its edges is marked. On an unmarked edge $ac$, orthogonality gives $p_a+p_c\leq1$. Equality would make this a marked edge, so $p_a+p_c<1$.

Suppose the graph contains no triangle. The marked pairs then partition the vertices. In each pair assign $1$ to the more probable event and $0$ to the other, choosing either event if both have probability $1/2$. Every event assigned $1$ has probability at least $1/2$. An unmarked edge cannot join two such events because its endpoint probabilities sum to less than $1$. The events assigned $1$ would therefore form a stable transversal of the selected contexts. This contradiction shows that the graph contains a triangle.

We enumerate connected graphs on three to thirteen vertices with minimum degree at least two, at least one triangle, and no four-cycle. For each graph $G$ we enumerate the matchings $M$ that cover every vertex outside the triangles and contain no triangle edge. If a stable set meets every triangle and every edge of $M$, it gives an NCHV assignment, so we discard the pair $(G,M)$.

The event probabilities restrict which matchings can occur. If $ab\in M$ and $ac$ is an unmarked edge, then $p_a+p_b=1>p_a+p_c$, so $p_b>p_c$. These strict inequalities cannot form a cycle. We also discard $(G,M)$ whenever $M$ contains a nonempty submatching in which every endpoint has an unmarked neighbor among the endpoints. To see why, choose an endpoint $u$ of largest probability and an unmarked neighbor $x$ among the endpoints. Denote by $y$ the partner of $x$. Then $p_x+p_y=1>p_x+p_u$, contrary to the choice of $u$.

We also compare the sums of probabilities on distinct triangles $C,D$. After taking all comparisons implied by transitivity, we test whether the vertices of the two triangles can be paired as follows. A vertex $i\in C$ may be paired with itself if it also belongs to $D$. For any other partner $j\in D$, the preceding comparisons must imply $p_i<p_j$. In any such pairing at least one inequality is strict because the triangles are distinct. This contradicts $\sum_{i\in C}p_i=\sum_{j\in D}p_j=1$.

No candidate with at most ten vertices remains. Table~\ref{tab:ghz3-census} gives the counts for 11 to 13 vertices before and after the triangle comparison. A second implementation independently enumerates the matchings and stable sets and reproduces each marked graph left by the comparison, up to isomorphism and with the same multiplicity. The geometric tests apply to the full list from before the comparison.

\begin{table}[htbp]
\caption{Three-dimensional GHZ candidates on 11 to 13 rays. The last three columns count the candidates before the triangle comparison, with each candidate counted once under the geometric test that excludes it.}
\label{tab:ghz3-census}
\centering
\small
\begin{tabular}{@{}rrrrrr@{}}
\toprule
& \multicolumn{2}{c}{Triangle comparison} & \multicolumn{3}{c}{Geometric exclusion}\\
\cmidrule(lr){2-3}\cmidrule(l){4-6}
Events & Before & After & Polynomial & Rational Gram & Rank four\\
\midrule
11 & 4 & 4 & 4 & 0 & 0\\
12 & 158 & 144 & 141 & 16 & 1\\
13 & 4,267 & 3,732 & 3,675 & 592 & 0\\
\bottomrule
\end{tabular}
\end{table}

{Once we choose the coordinate axes, the marked pairs determine further rays in terms of the proof state.}
For the polynomial test, choose the coordinate axes along the rays of a triangle or along the rays of an unmarked edge and their common perpendicular. In a triangle, all three event probabilities are positive, so the proof state has a nonzero component along each axis. For an unmarked edge $ij$, the three squared component magnitudes are $p_i$, $p_j$, and $1-p_i-p_j$, again all positive. After choosing the phases of the axes and rescaling, we may take the proof state to be $h=(a,b,1)^{\mathsf T}$ with $a,b>0$.

These coordinates also determine other rays. If a ray in a marked pair has a real representative $u$, its partner lies along $(u\times h)\times u$, which is proportional to the component of $h$ perpendicular to $u$. Two distinct rays with real representatives $u,v$ have as their common perpendicular the complex line spanned by $u\times v$. This argument uses real coordinates only for rays obtained by these steps. If the resulting vectors force two event rays to coincide or an event probability to vanish, the candidate is excluded.

For two such representatives $u,v$, an edge requires $u\cdot v=0$, and a marked edge also requires $\det(u,v,h)=0$. Either equality is impossible if its left-hand side has a fixed nonzero sign for $a,b>0$. To check the sign, we test whether all nonzero coefficients of the polynomial have the same sign, allowing multiplication by powers of the positive factors $1+a^2$ and $1+b^2$.

{For the remaining candidates, we turn from coordinates to inner products.}
The rational Gram test uses the projected vectors $|y_i\rangle=P_i|\psi\rangle$ and the context sums $\sum_{i\in C}|y_i\rangle=|\psi\rangle$. For $n$ events, Eqs.~\eqref{eq:gram-edge}--\eqref{eq:gram-normal} give affine equations for the Gram matrix, with the proof state in position $n+1$. For every rational vector $q$, positive semidefiniteness requires $q^{\mathsf T}(\operatorname{Re}\mathcal G)q\geq0$ for the full Gram matrix $\mathcal G$. We also have $p_i>0$ for each event, $p_i+p_j-2\operatorname{Re}\langle y_i|y_j\rangle>0$ for distinct events because their nonzero projections lie on distinct rays, and $1-p_i-p_j>0$ on each unmarked edge. Each certificate gives a positive rational combination of these inequalities in which all free parameters cancel. A negative sum, or a zero sum with at least one strictly positive term, rules out a realization.

For one candidate on twelve vertices, the full Hermitian equations force the imaginary part to vanish and determine a unique real Gram matrix of rank four. Such a Gram matrix cannot come from vectors in $\C^3$. Together the three geometric tests exclude all $4{,}429$ candidates, proving $g_3\geq14$.

\section{Enumeration and Certificates in Dimension Three}
\label{app:dimension-three}

Suppose that Theorem~\ref{thm:dimension-three} has a counterexample, and choose one with the fewest rays. Its full orthogonality graph $G$ is vertex-minimal, has $n\leq24$ vertices, and has no stable transversal of its triangles. For $n\leq23$, we reconstruct $G$ by restoring the closed neighborhood of a deleted vertex. At $n=24$ the choice of search depends on the maximum degree $\Delta$. If $\Delta\leq5$, each ray belongs to at most two triangles, and we can enumerate the triangle skeletons directly. If $\Delta\geq6$, we reconstruct the graph as in the case $n\leq23$.

\subsection{Reconstruction for at Most 23 Rays}
\label{app:m3-through23}

Choose a vertex $v$ of maximum degree $\Delta$. Denote its neighborhood by $A=N_G(v)$, the residual graph by $R=G\ominus v$, and the number of residual vertices by $k=|V(R)|$. To reconstruct $G$, we enumerate the possible graphs $R$. For each $R$, we determine the range of $\Delta$ as follows.

A vertex of $R$ can have at most one neighbor in $A$, since two such neighbors would form a four-cycle with the vertex and $v$. Thus $\delta(R)\geq\delta(G)-1\geq2$. We enumerate all four-cycle-free residual graphs of minimum degree at least two, including those with more than one component. Lemma~\ref{lem:m3-structure} gives $4\leq\Delta\leq k$. Together with $\Delta(R)\leq\Delta$ and $1+\Delta+k=n\leq23$, this gives
\begin{equation}
 4\leq k\leq18,\qquad
 \max\{4,\Delta(R)\}\leq \Delta\leq\min\{k,22-k\}.
 \label{eq:m3-through23-range}
\end{equation}

\begin{figure}[H]
\centering
\includegraphics[width=0.95\columnwidth]{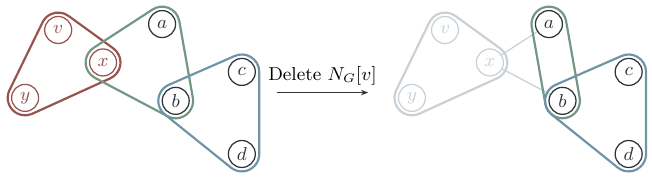}
\caption{Deleting $N_G[v]$ removes the triangle $\{v,x,y\}$, reduces the triangle $\{a,b,x\}$ to the pair $\{a,b\}$, and preserves the triangle $\{b,c,d\}$. The faded vertices in the right panel are those removed by the deletion.}
\label{fig:ks3-cnd}
\end{figure}

A triangle avoiding $v$ loses at most one vertex in the deletion (Figure~\ref{fig:ks3-cnd}). As shown in Section~\ref{sec:m3}, the inherited pairs form a matching $M$ on edges outside the triangles of $R$. The matching covers every vertex outside the residual triangles. Each endpoint has a neighbor in $A$ and therefore has degree at most $\Delta-1$ in $R$.

For each $R$ we enumerate all such matchings. If a stable set meets every triangle of $R$ and every pair in $M$, adjoining $v$ gives a stable set meeting every triangle of $G$. We therefore retain only the uncolorable pairs $(R,\mathcal K_3(R)\cup M)$.

The matching $M$ has a further restriction. It must be the unique perfect matching of the subgraph of $R$ induced by its endpoints. For $u\in V(R)$, denote its probability in the proof state by $p_u=|\langle r_u|r_v\rangle|^2$. If $uw\in M$, the third ray in the original triangle is orthogonal to $r_v$, so $p_u+p_w=1$. For any other neighbor $x$ of $u$ in $R$ we have $p_u+p_x\leq1$ by orthogonality. Equality would place $|r_v\rangle$ in the spans of both pairs. Since $u$ and $v$ are distinct, equality would then give
\[
 P_x|r_v\rangle=(I-P_u)|r_v\rangle=P_w|r_v\rangle\ne0.
\]
This would force the distinct rays $x$ and $w$ to coincide. Hence $p_u+p_x<1$.

Denote by $U$ the set of endpoints of $M$. Summing the pair probabilities over $M$ gives $\sum_{u\in U}p_u=|M|$. Every perfect matching of $R[U]$ counts each endpoint exactly once. A different matching would include an edge whose endpoint probabilities sum to less than one, giving a smaller total for the same endpoints. Hence $M$ is the unique perfect matching of $R[U]$.

{Each pair in $M$ lost a common neighbor when we deleted $N_G[v]$. Which pairs could have lost the same neighbor?}
To reconstruct $G$, we enumerate the pairwise disjoint sets $B_a=N_G(a)\cap V(R)$ for $a\in A$. If $a$ had two neighbors in $A$, they would form a four-cycle with $a$ and $v$. Thus the edges within $A$ form a matching, and $a$ has at most two neighbors outside $R$, counting $v$. The degree bound $\deg_G(a)\geq3$ therefore implies that $B_a$ is nonempty.

Every vertex of residual degree two must belong to some $B_a$, while a vertex of residual degree $\Delta$ cannot belong to any of these sets. An edge of $R$ forms a triangle with $a$ exactly when both endpoints lie in $B_a$. We therefore require $M=\bigcup_{a\in A}E(R[B_a])$.

The matching within the deleted neighborhood is nonempty because $v$ lies in a triangle. We enumerate all such matchings in $A$ and keep a completed graph if it satisfies the degree bounds, contains no four-cycle, and has every vertex in a triangle.

We test each completion for a stable transversal of its triangles. An NCHV assignment $f$ must satisfy $f(v)=0$, since $f(v)=1$ would give a stable transversal of the residual contexts. Once the sets $B_a$ are fixed, changing the matching within $A$ changes only the edges $ab$ of the matching and the corresponding triangles $\{v,a,b\}$. The same assignment $f$ therefore works for the new graph exactly when $f(a)+f(b)=1$ on each edge $ab$ of the new matching.

We use \texttt{geng} from \textsc{nauty}~\cite{McKayPiperno2014,NautyGuide2025} to enumerate the residual graphs $R$ in $3{,}082$ disjoint residue classes. Together they give $18{,}865{,}927{,}082$ inputs to the reconstruction. The search finds $5{,}031{,}665$ uncolorable completions, counting repetitions, and $2{,}746{,}014$ up to isomorphism. Six forbidden subgraphs exclude $2{,}745{,}923$ classes, and the projector identities in Appendix~\ref{app:m3-exact} exclude the remaining $91$.

\subsection{24 Rays with Maximum Degree at Most Five}
\label{app:m3-low24}

If two triangles of $G$ shared an edge, their third vertices would have two common neighbors. Thus each triangle through a vertex contributes two distinct neighbors. Since $\Delta\leq5$ and every vertex lies in a triangle, each ray belongs to either one or two triangles.

Denote the triangle skeleton by $S$. Its dual graph $H$ has one vertex for each triangle and one edge for each shared ray. Since two triangles share at most one ray and each triangle contains three rays, $H$ is simple and has maximum degree at most three. A four-cycle in $H$ would give a four-cycle on the shared rays in $S$. A three-cycle in $H$ is also impossible. Its three shared rays would form a fourth triangle in $S$ sharing an edge with each of the original three.

Let $t=|V(H)|$ be the number of triangles in $S$. Of the 24 rays, $|E(H)|$ belong to two triangles and the rest to one. Thus $3t=24+|E(H)|$ and $24\leq3t\leq48$, giving
\begin{equation}
 |E(H)|=3t-24,\qquad 8\leq t\leq16.
 \label{eq:m3-dual-order24}
\end{equation}
Conversely, we recover the skeleton by assigning a distinct ray label to each edge of $H$. At a vertex $a$, the labels of the incident edges together with $3-\deg_H(a)$ new labels give the three rays of its triangle. This determines $S$ up to relabeling. Enumerating the possible dual graphs, including disconnected graphs, gives $7{,}093$ nonisomorphic skeletons.

{With the triangles fixed, we ask which additional orthogonal pairs can rule out all stable transversals.}
An extra edge joining vertices at distance two in $S$ would create a triangle, and one at distance three would create a four-cycle. We therefore allow only pairs at distance at least four, taking distances between components to be infinite. For each allowed pair $e$, let $x_e$ indicate whether we add that edge. We impose the degree bounds and forbid combinations of added edges that create new triangles or four-cycles.

A completion keeps all the edges of $S$ and has the same triangles. Hence every stable transversal of the completion is also a stable transversal of $S$. The completion is uncolorable precisely when at least one added edge joins two vertices of each stable transversal $I$ of $S$. For each transversal this gives the clause
\[
 \bigvee_{\substack{e\text{ allowed}\\e\subseteq I}} x_e.
\]
If $I$ contains no allowed pair, it remains a stable transversal in every completion of $S$.

We test the remaining skeletons by Boolean satisfiability (SAT). When needed, we add geometric clauses that exclude combinations of edges incompatible with a realization in $\C^3$. To reduce equivalent cases, we use permutations preserving the skeleton and any prescribed edges, keeping a representative of every orbit.

For $10$ of the $7{,}093$ skeletons, we find a stable transversal that survives every admissible completion of that skeleton with $\Delta\leq5$. A single SAT proof excludes each of another $7{,}081$ skeletons. Of these, $7{,}046$ require only the original clauses and $35$ use additional geometric or symmetry clauses.

For the last two skeletons, first consider $\Delta=5$. Explicit permutations reduce the choices of a degree-five vertex and its five incident edges to eight cases altogether. We obtain one SAT proof for each case, giving $7{,}081+8=7{,}089$ proofs in total.

For $\Delta\leq4$ we check all $7{,}093$ skeletons. In $6{,}548$ cases there is a stable transversal that remains stable in every admissible completion. For each of the other $545$ skeletons, we choose a stable transversal and branch over all admissible edges between two of its vertices. Repeating this at each step yields no uncolorable completion.

\subsection{24 Rays with Maximum Degree at Least Six}
\label{app:m3-high24}

{For $\Delta\geq6$, a ray may belong to three triangles. A single edge of the dual graph can no longer record all three incidences, so we return to closed-neighborhood deletion.}
Deleting a vertex of maximum degree $\Delta$ and its neighbors leaves $k=23-\Delta$ vertices. We use the elementary upper bound in Lemma~\ref{lem:m3-structure} and search the full range $6\leq\Delta\leq11$. This includes degrees already excluded by $g_3\geq14$ and Eq.~\eqref{eq:cnd-degree-by-dimension}, which give $\Delta\leq9$. For each $\Delta$, we enumerate the residual graphs and inherited matchings and reconstruct the deleted neighborhood as in Appendix~\ref{app:m3-through23}.

Consider any nonempty submatching of $M$ and denote its set of endpoints by $U$. The induced graph $R[U]$ must contain a vertex of degree one. To see this, choose $u\in U$ of largest probability. If $u$ had a neighbor $x\in U$ other than its partner, the partner $y$ of $x$ would also lie in $U$. The strict inequality from Appendix~\ref{app:m3-through23} would give $p_u+p_x<1=p_y+p_x$ and hence $p_y>p_u$, contrary to the choice of $u$. We discard any matching that violates this condition.

We enumerate the residual graphs in $4{,}675$ disjoint batches, giving $6{,}445{,}904{,}523$ inputs to the reconstruction. The search finds $191{,}149{,}317$ uncolorable completions, counting repetitions. The forbidden subgraphs exclude $191{,}146{,}002$ of them. The remaining $3{,}315$ completions fall into $1{,}996$ isomorphism classes. For each class, a matching obstruction, incompatible squared overlaps, or a rational projector identity rules out a realization.

\subsection{Exact Geometric Exclusions}
\label{app:m3-exact}

{To test whether the remaining graphs admit a realization, we use the fact that each triangle represents a basis of $\C^3$.}
For unit representatives $|r_i\rangle$ and their projectors $P_i$, define the squared overlaps and real triple products by
\[
 p_{ij}=\operatorname{Tr}(P_iP_j)=|\langle r_i|r_j\rangle|^2,
 \qquad t_{ijk}=\operatorname{Re}\operatorname{Tr}(P_iP_jP_k).
\]
Cyclic permutations preserve the trace, and reversing the order takes its complex conjugate. Thus $t_{ijk}$ is symmetric in its three indices. Idempotence gives $t_{iij}=p_{ij}$, and $t_{ijk}=0$ whenever two of the rays are orthogonal. For each triangle $C$, we multiply the basis identity $\sum_{k\in C}P_k=I$ by $P_iP_j$ and take the real part of the trace to obtain
\begin{equation}
 \sum_{k\in C}t_{ijk}=p_{ij}.
 \label{eq:ks3-traces}
\end{equation}

For three rays $a,b,c$, the determinant of their Gram matrix satisfies $1-p_{ab}-p_{ac}-p_{bc}+2t_{abc}\geq0$. If $a,b,c$ have a common neighbor $u$, their rays lie in the two-dimensional space $r_u^\perp$. Their Gram matrix then has rank at most two, so
\begin{equation}
 1-p_{ab}-p_{ac}-p_{bc}+2t_{abc}=0.
 \label{eq:ks3-neighbor-plane}
\end{equation}
Since the rays are distinct, $1-p_{ij}>0$ for $i\ne j$. The verifier obtains the required constraints from the edges, triangles, and common neighbors of each graph. For each certificate it evaluates the specified rational linear combination and checks the sign in exact arithmetic. The contradiction for a forbidden subgraph uses only constraints that still hold after adding edges. Thus an injective edge-preserving map from that subgraph into a candidate excludes the candidate.

\subsection{Verification of the Enumerations}
\label{app:m3-replay}

In addition to checking the recorded search results, we regenerate selected inputs.

For $n\leq23$, we reconstruct the isomorphism classes of completed graphs and check that they are uncolorable. We verify the embeddings of the six forbidden subgraphs and the projector identities excluding the remaining $91$ classes.

For $n=24$ and $\Delta\leq5$, we verify the enumeration of triangle skeletons and the SAT proofs, including the geometric clauses and symmetry reductions.

For $n=24$ and $\Delta\geq6$, we verify the embeddings of the forbidden subgraphs. For every remaining completion, we check its isomorphism to the class representative and the geometric certificate excluding that representative.

We asked ChatGPT and Codex to suggest forbidden subgraphs, examine the arguments for the degree bounds, and help draft and revise code for the graph searches and certificate checks. The criteria for excluding candidates are the combinatorial and geometric conditions described in this appendix.

The Data Availability Statement explains how to obtain the search records.

\section{The Uniqueness of CEG18}
\label{app:basic-search}

Let $Q$ be the full orthogonality graph of an 18-ray KS proof in $\C^4$. Choose a relation-minimal spanning subgraph $H$ of $Q$ as in Section~\ref{sec:uniqueness}. Up to relabeling, the only possible $H$ is the graph formed by the 54 edges of the nine bases in Figure~\ref{fig:ceg-skeleton}. We establish this by enumerating the possible basic graphs and their extensions. The 54 orthogonality relations then determine the rays up to a global unitary transformation, and thus determine $Q$.

\subsection{Enumerating Basic Graphs and Their Extensions}
\label{app:generation}

The four-cliques of $H$ cover all 18 vertices. Their union is the basic graph $\Bfour(H)$. We enumerate the possible basic graphs and then consider additional edges that preserve their four-cliques. Throughout the search, distinct vertices represent distinct rays. Adjacent vertices must represent orthogonal rays, and the inner product of rays at nonadjacent vertices is unrestricted.

Starting with the empty graph, we add a four-clique on $k$ existing vertices and $4-k$ new vertices for each $0\leq k\leq4$. We skip sets that already form a four-clique. Taking $k=0$ includes disjoint bases. Taking $k=4$ allows another basis on the existing rays even when all 18 vertices are present.

The graph $Q$ has 18 vertices, and Lemma~\ref{lem:cnd-degree} gives $\Delta(Q)\leq7$. We discard graphs that exceed either bound or contain one of the thirteen forbidden subgraphs in Appendix~\ref{app:obstructions}. We also discard a graph if two of its four-cliques share three rays, since the three rays determine their common orthogonal complement and hence the fourth ray. This also rules out $K_5$. Every partial union of four-cliques of $H$ is a subgraph of $Q$, so it satisfies all these restrictions in any order of adding the cliques. We use canonical labeling with \textsc{nauty}~\cite{McKayPiperno2014} to retain one representative of each isomorphism class.

Starting from each 18-vertex basic graph, we search for uncolorable extensions. Every graph $S$ in the search has exactly the four-cliques of its starting graph, so isomorphic graphs admit the same extensions up to relabeling. After discarding isomorphic copies, we test $S$ by deleting the closed neighborhood of each degree-seven vertex (Appendix~\ref{app:ceg-deletion}). We then apply the global and local Lov\'asz bounds (Appendix~\ref{app:theta}).

If the four-cliques of $S$ have no stable transversal, we record the graph as an uncolorable terminal graph. If a stable transversal exists, an extension preserving the bases can eliminate it only by adding an edge between two of its vertices. A missing edge is admissible if both endpoints have degree below seven and adding it creates no new four-clique. Choose a stable transversal $T$ with the fewest such edges between its vertices. If there are none, $T$ survives every admissible extension and the branch ends. Otherwise we branch over those edges, adding one in each branch.

To see why the search reaches every possible $H$ up to relabeling, start with $\Bfour(H)$ and suppose that the current graph satisfies
\[
 \Bfour(H)\subseteq S\subseteq H\subseteq Q.
\]
By Appendix~\ref{app:ceg-deletion}, $S$ passes the deletion test. The original rays realize $S$, so it also passes both Lov\'asz tests. If $S$ is colorable, its chosen stable transversal $T$ meets every four-clique of $H$ because $S$ and $H$ have the same four-cliques. Since $H$ is uncolorable, two vertices of $T$ must be adjacent in $H$. Adding their edge keeps the graph inside $H$, so the edge is admissible. We can therefore follow a branch inside $H$. Relation minimality implies that its first uncolorable graph is $H$ itself.

\subsection{Forbidden Subgraphs in Dimension Four}
\label{app:obstructions}

{Even a few prescribed orthogonalities can force two distinct vertices to represent the same ray.}
None of the following thirteen graphs admits a representation by distinct rays in $\F^4$, for $\F=\R$ or $\C$. Any representation of a candidate graph would restrict to a representation of each of its subgraphs. We can therefore exclude a candidate as soon as it contains one of the thirteen graphs.

We use each vertex label to denote its ray. The common neighbors of two distinct vertices $a,b$ lie in the plane $\Pi_{ab}=\Span(a,b)^\perp$, and any two of their rays span that plane. A ray in a plane has a unique orthogonal partner in the plane. Each caption gives the graph6 encoding of the corresponding graph.

\newenvironment{obstructionblock}[3]{%
 \par\smallskip\noindent
 \begin{minipage}[t]{0.27\textwidth}
 \vspace{0pt}\centering
 #3%
 \captionsetup{hypcap=false,skip=3pt,font=footnotesize,justification=centering}%
 \captionof{figure}{#1}\label{#2}
 \end{minipage}\hfill
 \begin{minipage}[t]{0.70\textwidth}\vspace{0pt}%
 \ignorespaces
}{\end{minipage}\par\smallskip}

\begin{obstructionblock}{$O_{5,1}$ \enspace\code{Dr\{}}{fig:obstruction-5-1}{\includegraphics[width=2.59cm]{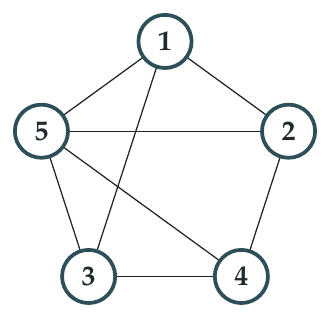}}
The three parts of $K_{2,2,1}$ are $\{1,4\}$, $\{2,3\}$, and $\{5\}$. They span mutually orthogonal subspaces of dimensions $2,2,1$ because the rays in each part are distinct. Their direct sum would have dimension five.
\end{obstructionblock}

\begin{obstructionblock}{$O_{7,1}$ \enspace\code{FQo\textasciitilde g}}{fig:obstruction-7-1}{\includegraphics[width=2.59cm]{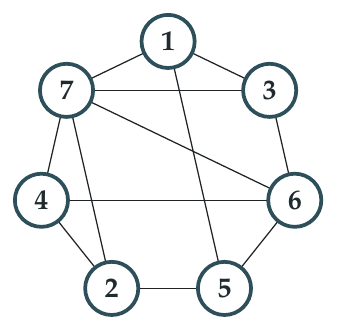}}
The planes $\Pi_{16}$ and $\Pi_{26}$ both contain the rays $5$ and $7$, so both equal $\Span(5,7)$. Both $3\in\Pi_{16}$ and $4\in\Pi_{26}$ are orthogonal to $7$ in this plane, so they must coincide.
\end{obstructionblock}

\begin{obstructionblock}{$O_{7,2}$ \enspace\code{Fqdhw}}{fig:obstruction-7-2}{\includegraphics[width=2.59cm]{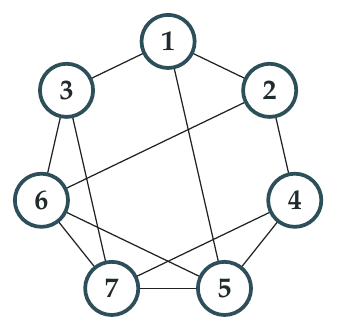}}
Rays $1$ and $6$ span both $\Pi_{35}$ and $\Pi_{25}$. The rays $7\in\Pi_{35}$ and $4\in\Pi_{25}$ therefore lie in the same plane as $6$. Within that plane, $4$ and $6$ are both orthogonal to $7$, so they must coincide.
\end{obstructionblock}

\begin{obstructionblock}{$O_{8,1}$ \enspace\code{G?Nefs}}{fig:obstruction-8-1}{\includegraphics[width=2.59cm]{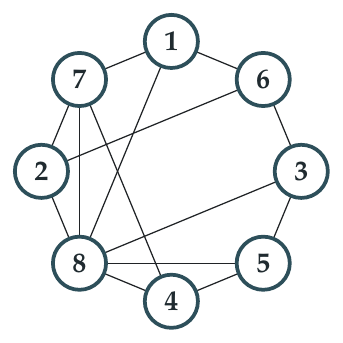}}
Rays $6,7,8$ lie in $\Pi_{12}$. Ray $3$ is orthogonal to $6,8$, and ray $4$ is orthogonal to $7,8$. Thus $3$ and $4$ span $\Pi_{12}^\perp$. Ray $5$, orthogonal to both, lies in $\Pi_{12}$. There $5$ and $7$ are both orthogonal to $8$ and must coincide.
\end{obstructionblock}

\begin{obstructionblock}{$O_{8,2}$ \enspace\code{G?svNg}}{fig:obstruction-8-2}{\includegraphics[width=2.59cm]{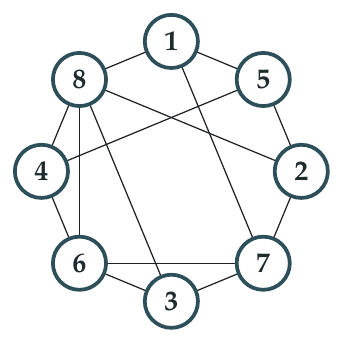}}
Rays $5,7,8$ lie in $\Pi_{12}$. Ray $3$ is orthogonal to $7,8$, and ray $4$ is orthogonal to $5,8$. Thus $3$ and $4$ span $\Pi_{12}^\perp$. Ray $6$ is orthogonal to $3,4$ and to $7,8$, so it would be orthogonal to all of $\F^4$.
\end{obstructionblock}

\begin{obstructionblock}{$O_{8,3}$ \enspace\code{G?dffw}}{fig:obstruction-8-3}{\includegraphics[width=2.59cm]{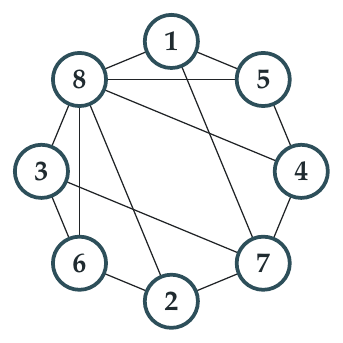}}
Rays $7$ and $8$ span both $\Pi_{14}$ and $\Pi_{23}$. In this common plane, $5\in\Pi_{14}$ and $6\in\Pi_{23}$ are both orthogonal to $8$ and hence coincide.
\end{obstructionblock}

\begin{obstructionblock}{$O_{8,4}$ \enspace\code{G?o\textasciitilde fg}}{fig:obstruction-8-4}{\includegraphics[width=2.59cm]{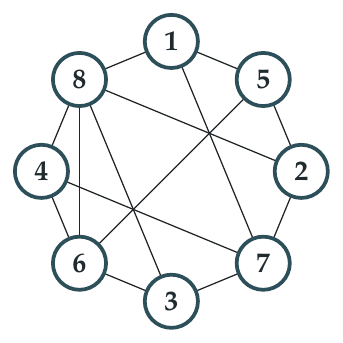}}
Rays $7$ and $8$ span both $\Pi_{34}$ and $\Pi_{12}$. It follows that $6\in\Pi_{34}$ and $5\in\Pi_{12}$ lie in $\Span(7,8)$. Within this plane, $5$ and $8$ are both orthogonal to $6$ and must coincide.
\end{obstructionblock}

\begin{obstructionblock}{$O_{8,5}$ \enspace\code{Gk\_ax\{}}{fig:obstruction-8-5}{\includegraphics[width=2.59cm]{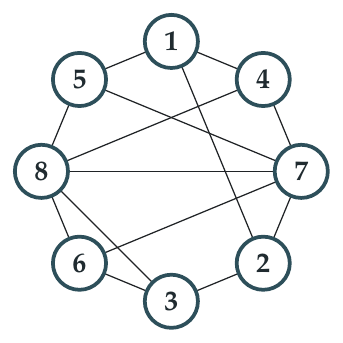}}
Rays $1,7,8$ lie in $\Pi_{45}$. Ray $2$ is orthogonal to $1,7$, and ray $6$ is orthogonal to $7,8$. Thus $2$ and $6$ span $\Pi_{45}^\perp$. Their common neighbor $3$ lies in $\Pi_{45}$. Both $3$ and $7$ are orthogonal to $8$ in this plane, so they must coincide.
\end{obstructionblock}

\begin{obstructionblock}{$O_{8,6}$ \enspace\code{GCDnVg}}{fig:obstruction-8-6}{\includegraphics[width=2.59cm]{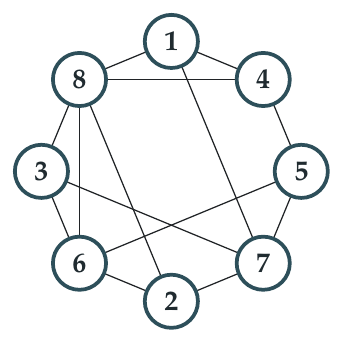}}
Rays $6,7,8$ lie in $\Pi_{23}$. Ray $5$ is orthogonal to $6,7$, and ray $1$ is orthogonal to $7,8$. Thus $5$ and $1$ span $\Pi_{23}^\perp$. Their common neighbor $4$ lies in $\Pi_{23}$. Both $4$ and $6$ are orthogonal to $8$ in this plane, so they must coincide.
\end{obstructionblock}

\begin{obstructionblock}{$O_{8,7}$ \enspace\code{G?\}reK}}{fig:obstruction-8-7}{\includegraphics[width=2.59cm]{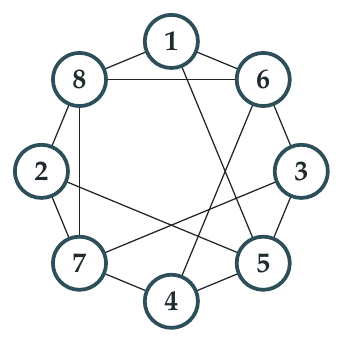}}
Rays $5,6,7$ lie in $\Pi_{34}$. Ray $1$ is orthogonal to $5,6$, and ray $2$ is orthogonal to $5,7$. Thus $1$ and $2$ span $\Pi_{34}^\perp$. Ray $8$ is orthogonal to $1,2$ and to $6,7$, so it would be orthogonal to all of $\F^4$.
\end{obstructionblock}

\begin{obstructionblock}{$O_{8,8}$ \enspace\code{GCXsvK}}{fig:obstruction-8-8}{\includegraphics[width=2.59cm]{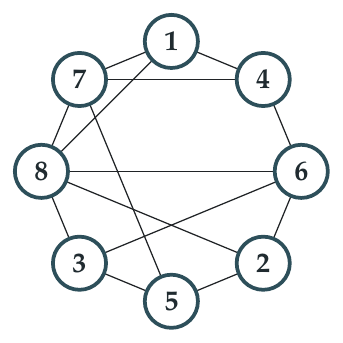}}
Rays $5,6,8$ lie in $\Pi_{23}$. Since ray $7$ is orthogonal to $5$ and $8$, it is orthogonal to the whole plane and hence to $6$. The rays $1,6,7$ lie in $\Pi_{48}$. Within this plane, $1$ and $6$ are both orthogonal to $7$, so they must coincide.
\end{obstructionblock}

\begin{obstructionblock}{$O_{8,9}$ \enspace\code{GqG]X\{}}{fig:obstruction-8-9}{\includegraphics[width=2.59cm]{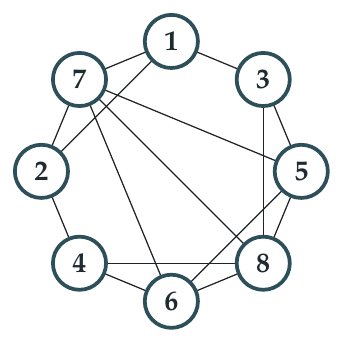}}
Rays $5,6,7,8$ form an orthogonal basis. Since $4$ lies in $\Span(5,7)$, the rays $4,7$ span this plane, and their common neighbor $2$ lies in $\Span(6,8)$. Similarly, $3$ lies in $\Span(6,7)$, so the common neighbor $1$ of $3,7$ lies in $\Span(5,8)$. Ray $1$ is therefore orthogonal to $6$. The edge $(1,2)$ makes it orthogonal to $2$ as well. Since $\Span(2,6)=\Span(6,8)$, ray $1$ is orthogonal to $8$ and must coincide with $5$.
\end{obstructionblock}

\begin{obstructionblock}{$O_{8,10}$ \enspace\code{GdLJK\{}}{fig:obstruction-8-10}{\includegraphics[width=2.59cm]{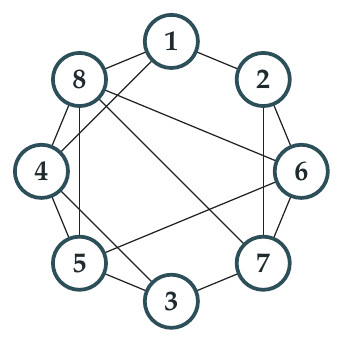}}
Rays $1,6,7$ lie in $\Pi_{28}$, and $4,5,7$ lie in $\Pi_{38}$. Since ray $6$ is orthogonal to $5,7$, it is orthogonal to $\Pi_{38}$ and hence to $4$. In turn, $4$ is orthogonal to $1,6$, so it is orthogonal to $\Pi_{28}$ and hence to $7$. Ray $4$ is also orthogonal to $5$. It would therefore be orthogonal to $\Span(5,7)$, the plane that contains it.
\end{obstructionblock}

\subsection{Closed-Neighborhood Deletion at Degree-Seven Vertices}
\label{app:ceg-deletion}

{Once a vertex has seven neighbors, we can apply the ten-ray classification before adding the remaining edges.}
Suppose $\Bfour(H)\subseteq S\subseteq H\subseteq Q$. If $v$ has degree seven in $S$, then $S$ already contains every edge of $Q$ incident to $v$, since $\Delta(Q)\leq7$. Thus
\[
 N_S[v]=N_H[v]=N_Q[v].
\]
Deleting this closed neighborhood leaves the same ten vertices in all three graphs. The ten-ray GHZ classification gives two necessary conditions on $S\ominus v$.

Each four-clique of $H$ avoiding $v$ is a basis. Removing the neighbors of $v$ leaves a context whose span contains $|r_v\rangle$, because the removed rays are orthogonal to $|r_v\rangle$. An assignment meeting these context constraints and respecting the edges of $H\ominus v$ would extend to $H$ by assigning one to $v$ and zero to its neighbors. Since $H$ is uncolorable, no such assignment exists on $H\ominus v$. Adding the remaining edges of $Q\ominus v$ cannot produce one.

In $Q\ominus v$, choose an inclusion-minimal uncolorable subfamily of the inherited contexts. By Lemma~\ref{lem:ghz-irredundant}, it covers all ten vertices. The graph $Q\ominus v$ includes every orthogonal pair, so the resulting graph--context pair is faithful. By Appendix~\ref{app:gram}, the only possibilities in $\C^4$ are $H_3$ and $H_4$ with their respective contexts in Table~\ref{tab:ghz-templates}. The inclusion $S\ominus v\subseteq Q\ominus v$ therefore makes the residual graph of the current candidate isomorphic to a spanning subgraph of $H_3$ or $H_4$.

Every pair of rays in a selected context comes from a four-clique of $H$. Its edge therefore belongs to $\Bfour(H)$ and survives in $S\ominus v$. For $H_3$, the selected contexts account for all 21 edges. For $H_4$ they account for 19 of the 21 edges, leaving out $(2,9)$ and $(5,A)$. The swaps $(2\,8)$, $(4\,5)$, and $(7\,9)$ identify the graph on these 19 edges with $H_1$. Hence $S\ominus v$ must contain a spanning copy of $H_1$ or $H_3$.

\subsection{Weighted Lov\'asz Bounds}
\label{app:theta}

{The complete bases give further restrictions even when no vertex has degree seven.}
In a realization of $S$ in $\C^4$, each four-clique is a basis. We assign each vertex a weight equal to the number of bases containing it. With these weights, the Lov\'asz number of $S$ equals the number of bases. After deletion at $v$, the weighted Lov\'asz number of $S\ominus v$ equals the number of bases avoiding $v$.

For a graph $G$ with nonnegative vertex weights $w$, denote by $s$ the vector with entries $s_u=\sqrt{w(u)}$. For the weighted Lov\'asz number~\cite{Lovasz1979}, we follow the orthogonality convention of Cabello et al.~\cite{CabelloSeveriniWinter2014}. We use the semidefinite formulation given in Appendix~A of Ref.~\cite{AcinEtAl2017}, namely
\begin{equation}
 \vartheta(G,w)=\max_{\substack{X\succeq0,\ \operatorname{Tr}X=1\\
 X_{uv}=0\ ((u,v)\in E(G))}}s^{\mathsf T}Xs ,
 \label{eq:weighted-theta}
\end{equation}
where $X$ is a real symmetric matrix indexed by the vertices. We set $\vartheta(G,w)=0$ when $V(G)$ is empty.

Let $\mathcal C\subseteq\mathcal K_4(G)$ cover $V(G)$. For each vertex $u$, define its incidence weight by
\[
 w(u)=\bigl|\{C\in\mathcal C:u\in C\}\bigr|.
\]
In the search we take $G=S$ and $\mathcal C=\mathcal K_4(S)$.

{We first derive an upper bound from the clique cover and show that a four-dimensional realization attains it.}

\begin{proposition}
\label{prop:global-theta}
If $G$ admits a representation by distinct rays in $\C^4$, then $\vartheta(G,w)=|\mathcal C|$.
\end{proposition}

\begin{proof}
Denote the number of cliques by $m=|\mathcal C|$. If $m=0$, then $V(G)$ is empty and the equality holds by definition. Suppose $m>0$ and choose a feasible matrix $X$ with Gram vectors $|\xi_u\rangle$. Define the clique vectors and their sum by
\[
 |\eta_C\rangle=\sum_{u\in C}\frac{|\xi_u\rangle}{\sqrt{w(u)}},
 \qquad
 |\eta\rangle=\sum_{C\in\mathcal C}|\eta_C\rangle
 =\sum_u\sqrt{w(u)}\,|\xi_u\rangle.
\]
The Gram vectors within each clique are mutually orthogonal. Since each vertex $u$ belongs to exactly $w(u)$ cliques in $\mathcal C$, we have
\[
 \begin{aligned}
 \sum_C\langle\eta_C|\eta_C\rangle
 &=\sum_C\sum_{u\in C}\frac{\langle\xi_u|\xi_u\rangle}{w(u)}\\
 &=\sum_u\langle\xi_u|\xi_u\rangle
 =\operatorname{Tr}X=1.
 \end{aligned}
\]
The Cauchy--Schwarz inequality gives
\[
 s^{\mathsf T}Xs=\langle\eta|\eta\rangle
 \leq m\sum_C\langle\eta_C|\eta_C\rangle=m.
\]
Thus the clique cover alone gives the upper bound.

To attain this bound, fix a four-dimensional realization of $G$. Since each $C\in\mathcal C$ is an orthonormal basis, we have
\[
 T:=\sum_u w(u)P_u
 =\sum_{C\in\mathcal C}\sum_{u\in C}P_u
 =mI_4.
\]
For any unit state $|h\rangle$, let $X^0$ be the Gram matrix of the vectors $\sqrt{w(u)}P_u|h\rangle$. Its entries vanish on edges, and
\[
 \operatorname{Tr}X^0=\langle h|T|h\rangle=m,\qquad
 s^{\mathsf T}X^0s=\langle h|T^2|h\rangle=m^2.
\]
The real part has the same trace and objective value and is a real positive semidefinite matrix. Thus $\operatorname{Re}(X^0)/m$ is feasible and attains $m$.
\end{proof}

{After deletion, the clique cover still gives an upper bound. The choice of state now matters for attaining it.}
For $C\in\mathcal C$ with $v\notin C$, the residual rays $C\setminus N_G[v]$ may form an incomplete context. Their span still contains $|r_v\rangle$, so the same Gram construction attains the upper bound when $|h\rangle=|r_v\rangle$.

Denote the indexed family of residual contexts by $\mathcal D_v=(C\setminus N_G[v])_{C\in\mathcal C,\ v\notin C}$. For each $u\in V(G\ominus v)$, let $w_v(u)$ count the members of $\mathcal D_v$ containing $u$, including repetitions. Since $u$ is not adjacent to $v$, every clique containing $u$ avoids $v$. Hence $w_v(u)=w(u)>0$.

\begin{proposition}
\label{prop:local-theta}
Under the hypotheses of Proposition~\ref{prop:global-theta}, $\vartheta(G\ominus v,w_v)=|\mathcal D_v|$ for every vertex $v$.
\end{proposition}
\begin{proof}
Applying the same Cauchy--Schwarz argument to the clique cover $\mathcal D_v$ gives the upper bound $|\mathcal D_v|$. If $\mathcal D_v$ is empty, the residual graph has no vertices. Otherwise, take $|h\rangle=|r_v\rangle$. For each $C\in\mathcal C$ with $v\notin C$, the rays removed from $C$ are orthogonal to $|h\rangle$. Hence
\[
 \sum_{u\in C\setminus N_G[v]}P_u|h\rangle
 =\sum_{u\in C}P_u|h\rangle
 =|h\rangle.
\]
Summing over these bases gives
\[
 \sum_{u\in V(G\ominus v)}w_v(u)P_u|h\rangle=|\mathcal D_v|\,|h\rangle.
\]
The Gram construction in Proposition~\ref{prop:global-theta} therefore attains $|\mathcal D_v|$.
\end{proof}

A candidate is excluded if an upper bound on its weighted Lov\'asz number falls below the value required by Proposition~\ref{prop:global-theta} or~\ref{prop:local-theta}. For either test, denote the nonempty graph by $G$ and its positive incidence weights by $w$. Set $W=\operatorname{diag}(w(u))$ and $D=W^{1/2}$, and take $M$ as in Eq.~\eqref{eq:affine-certificate-matrix}, with rational coefficients $\tau$ and $z_{ij}$. If $M\succeq0$, then every feasible $X$ satisfies
\[
 0\leq\operatorname{Tr}(DMDX)=\tau-s^{\mathsf T}Xs,
\]
since the edge terms vanish and $DJD=ss^{\mathsf T}$. Thus $\vartheta(G,w)\leq\tau$.

We obtain numerical values for $\tau$ and $z_{ij}$ using CVXPY~1.9.2~\cite{DiamondBoyd2016,AgrawalEtAl2018} with the solver Clarabel~0.11.1~\cite{GoulartChen2026}. We then approximate these values by rationals. For each candidate, the verifier reconstructs the edges, the incidence weights, and the value required for a realization. It checks $M\succeq0$ by taking Schur complements in exact rational arithmetic. This test excludes the candidate only if the verified bound gives $\tau<|\mathcal C|$ globally or $\tau<|\mathcal D_v|$ for some vertex $v$.

\subsection{The Surviving Graph and Its Realization}
\label{app:audit}

Of the $14{,}826$ nonisomorphic basic graphs, $898$ pass the closed-neighborhood deletion test, and $838$ of these also pass both Lov\'asz tests. Exactly one of these $838$ basic graphs is already uncolorable. Extending the other $837$ gives no further uncolorable terminal graph (Table~\ref{tab:search-audit}).

The supplementary files list the starting graphs. For every graph visited, they give its children, an isomorphism to an earlier graph, or a certificate for ending the branch. An explicit relabeling identifies the unique uncolorable terminal graph with the skeleton in Figure~\ref{fig:ceg-skeleton}. By the completeness argument in Appendix~\ref{app:generation}, every relation-minimal graph $H$ obtained from an 18-ray KS proof in $\C^4$ is isomorphic to that skeleton.

\begin{table}[htbp]
\caption{Outcomes of the 18-ray search. Every visit to a basic graph or an extension counts once, even when the graph is isomorphic to one already visited. The search generates child graphs only for visits in the row labeled \emph{Expanded}.}
\label{tab:search-audit}
\centering
\setlength{\tabcolsep}{4pt}
\begin{tabularx}{\linewidth}{@{}Lrrr@{}}
\toprule
Outcome & Basic graphs & Extensions & Total\\
\midrule
Excluded by closed-neighborhood deletion & 13,928 & 7,676 & 21,604\\
Isomorphic to an earlier graph & 0 & 902 & 902\\
Excluded by global theta bound & 26 & 0 & 26\\
Excluded by local theta bound & 34 & 8 & 42\\
Uncolorable & 1 & 0 & 1\\
Expanded & 837 & 1,710 & 2,547\\
\midrule
Total & 14,826 & 10,296 & 25,122\\
\bottomrule
\end{tabularx}
\end{table}

To check uncolorability and relation minimality, arrange the nine bases in the cyclic order
\[
 \ctx{123A},\ \ctx{145B},\ \ctx{ABGH},\ \ctx{CDGI},\ \ctx{EFHI},\
 \ctx{589F},\ \ctx{468D},\ \ctx{267C},\ \ctx{379E},
\]
where $A,\ldots,I$ denote vertices $10,\ldots,18$. Consecutive bases in this order share exactly one ray, and each ray belongs to exactly two bases. Summing the nine basis equations for an assignment would give $9=2\sum_u f(u)$, which is the parity contradiction of Cabello et al.~\cite{CabelloEtAl1996}.

Now delete any one of the 54 edges. Label the nine bases $C_0,\ldots,C_8$ in the same cyclic order, choosing as $C_0$ the unique basis that contained the deleted edge. For each pair
\[
 (C_1,C_2),\quad(C_3,C_4),\quad(C_5,C_6),\quad(C_7,C_8),
\]
assign $1$ to the unique ray shared by its two bases, and assign $0$ to every other ray. Each ray occurs in exactly two bases, so each of $C_1,\ldots,C_8$ contains one selected ray and $C_0$ contains none. Every retained edge belongs to one of the original nine bases. Since none of these bases contains two selected rays, the assignment respects every retained edge. Deleting any edge thus makes the skeleton colorable, proving relation minimality.

{The nine bases fix the 54 edges of the skeleton. We now determine which further orthogonalities they imply.}
Yu and Oh~\cite{YuOh2011} proved that the 54 orthogonality relations of the nine bases determine the 18 rays in $\C^4$ up to a global unitary transformation. Unitary transformations preserve orthogonality, so one realization suffices to determine the full orthogonality graph $Q$. The columns of $X$ give representatives of the rays in vertex order, before normalization.
\begin{equation}
 X_{1:9}=
 \begin{pmatrix}
 1&0&0&0&0&1&1&1&1\\
 0&0&0&1&1&1&-1&0&1\\
 0&1&1&1&-1&-1&0&0&1\\
 0&-1&1&0&0&-1&0&1&-1
 \end{pmatrix},
 \label{eq:ceg-coordinates-left}
\end{equation}
\begin{equation}
 X_{10:18}=
 \begin{pmatrix}
 0&0&1&1&1&-1&1&1&0\\
 1&0&1&-1&1&1&0&0&1\\
 0&0&1&1&-1&1&-1&1&0\\
 0&1&1&-1&1&1&0&0&-1
 \end{pmatrix}.
 \label{eq:ceg-coordinates-right}
\end{equation}

The columns span $\R^4$ and represent 18 distinct rays. The zeros above the diagonal of $X^{\mathsf T}X$ give the 54 edges of the skeleton and exactly nine additional orthogonal pairs,
\begin{equation}
 \{(1,18),(2,15),(3,13),(4,14),(5,12),(6,17),(7,11),(8,10),(9,16)\}.
 \label{eq:ceg-extra-edges}
\end{equation}
These nine orthogonalities hold in every realization of the skeleton in $\C^4$. Thus $Q$ is the 63-edge orthogonality graph of CEG18, and every 18-ray KS proof in $\C^4$ is equivalent to CEG18 up to relabeling and a global unitary transformation.

\begin{figure}[H]
\centering
\includegraphics[width=\linewidth]{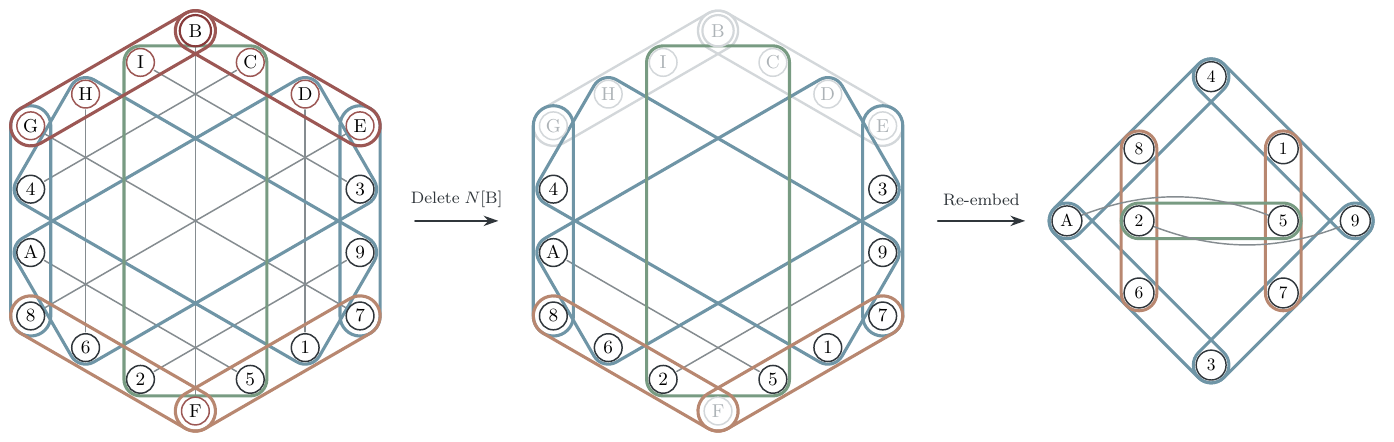}
\caption{Closed-neighborhood deletion in CEG18. The left panel shows the full graph. Deleting ray $B$ and its seven neighbors leaves the ten rays with positive probability in state $B$ (middle). The right panel shows the same rays with the labeling of $H_4$. Capsules indicate contexts. The first two panels use different labels from Figure~\ref{fig:ceg-skeleton}.}
\label{fig:ceg18-cnd-h4}
\end{figure}

\section{The Five-Dimensional Lower Bound}
\label{app:lower-bounds}

Consider a KS proof of minimum size $n=m_5$ in $\C^5$, and denote its full orthogonality graph by $G$. Choose a vertex $v$ of maximum degree $\Delta$. Corollary~\ref{cor:preliminary} and Lemmas~\ref{lem:cek} and~\ref{lem:cnd-degree} give
\[
 n\geq18,\qquad 7\leq\Delta\leq n-11.
\]
If $n=18$, then $\Delta=7$. If $n=19$, then $\Delta\in\{7,8\}$. We treat $(n,\Delta)=(18,7)$ and $(19,8)$ together, since deleting $N_G[v]$ leaves $n-\Delta-1=10$ rays in either case.

By Lemma~\ref{lem:cnd}, the ten remaining rays give a GHZ proof with state $|r_v\rangle$. Choose an inclusion-minimal uncolorable subfamily of the inherited contexts. The graph $G\ominus v$ includes every orthogonal pair among the ten rays, so this graph--context pair is faithful. Appendix~\ref{app:gram} identifies it, up to relabeling, with $H_3$, $H_4$, or $H_5$. The Gram matrix of $H_5$ has rank six, leaving $H_3$ and $H_4$ as the two possibilities in dimension five. For each selected context $A$, choose an original five-ray basis $C$ from which it is inherited and denote its completion set by $Q_A=C\cap N_G(v)$.

{In $H_3$ we count the neighbors of a completion ray, and in $H_4$ we count the neighbors required at $v$.}
In $H_3$, denote the only vertex in $Q_{\ctx{268A}}$ by $u$. The four rays of $\ctx{268A}$ span all ten residual rays (Appendix~\ref{app:ghz-geometry}), so $u$ is adjacent to all ten. Since $u\in N_G(v)$, the deleted vertex gives an eleventh neighbor. Thus $\deg_G(u)\geq11$, contrary to $\Delta\leq8$.

In $H_4$, completing each of the five triples $A\in\mathcal T_4$ to a five-ray basis requires a set $Q_A\subseteq N_G(v)$ of two rays. Any two distinct triples in $\mathcal T_4$ together span all ten residual rays (Appendix~\ref{app:ghz-geometry}), so their completion sets are disjoint by Lemma~\ref{lem:completion-packing}. The five triples thus require ten distinct neighbors of the deleted vertex. This gives $\deg_G(v)\geq5\cdot2=10$, contrary to $\Delta\leq8$.

Ruling out $(18,7)$ gives $m_5\geq19$. A 19-ray KS proof in $\C^5$ would therefore have minimum size. The exclusion of $(19,8)$ leaves maximum degree seven as its only possibility, and deleting $N_G[v]$ would leave eleven rays.

\section{The Uniqueness of LBPC21}
\label{app:lbpc}

Let $G$ be the full orthogonality graph of a 21-ray KS proof in $\C^6$. In the proof of Theorem~\ref{thm:lbpc-unique}, the enumeration identifies $G$ up to isomorphism with the line graph $L(K_7)$. Deleting the closed neighborhood of one vertex then gives the GHZ proof $H_5$. Its Gram matrix fixes the ten residual rays and the proof state up to a global unitary transformation. Completing the original bases determines the other ten rays up to interchange of two basis labels.

\subsection{Enumerating Basic Graphs and Their Extensions}
\label{app:lbpc-search}

By Theorem~\ref{thm:m6}, the proof has minimum size, so $G$ is vertex-minimal. Every vertex therefore belongs to a six-clique by Lemma~\ref{lem:vertex-minimal-support}, and Lemma~\ref{lem:cnd-degree} gives $\Delta(G)\leq10$. A vertex outside a six-clique has at most four neighbors in it. A ray orthogonal to five members of a basis would coincide with its sixth member.

The basic graph of $G$ is the union of its six-cliques. Starting with one six-clique, we add another on $k$ existing vertices and $6-k$ new ones for each $0\leq k\leq6$. We skip sets that already form a six-clique. Taking $k=0$ includes disjoint bases, and taking $k=6$ includes further bases on existing rays even when all 21 vertices are present.

We discard graphs with more than 21 vertices and graphs violating either degree restriction. Among the remaining graphs, we keep one representative of each isomorphism class. Every partial union of the six-cliques of $G$ is a subgraph of $G$ and satisfies the same restrictions. The six-cliques cover all vertices, so the basic graph of $G$ occurs among the $57{,}966$ nonisomorphic graphs of order 21 found in this way.

From each basic graph we search for uncolorable extensions as in Appendix~\ref{app:generation}. A missing edge is admissible if adding it preserves both degree restrictions and creates no new six-clique. If the current six-cliques have no stable transversal, we record an uncolorable terminal graph. Otherwise, a transversal can be eliminated while preserving the bases only by adding an edge between two of its vertices. Choose a stable transversal $T$ with as few admissible edges as possible between its vertices. If there are none, $T$ survives every admissible extension and the branch ends. If there are any, we branch on each of them.

The search must reach an uncolorable spanning subgraph of $G$. Start at the basic graph of $G$ and suppose the current graph $S\subseteq G$ is colorable. Because $S$ and $G$ have the same six-cliques, the chosen stable transversal $T$ of $S$ meets every basis of $G$. Since $G$ is uncolorable, some pair of vertices of $T$ must be adjacent in $G$. Adding that edge preserves both degree restrictions and creates no new six-clique. At least one branch therefore stays inside $G$. Each step adds an edge, so this branch must reach an uncolorable terminal graph.

At every step the union of the six-cliques is the original basic graph. Isomorphic intermediate graphs therefore admit the same extensions up to relabeling, and we need consider an isomorphism class only once in each search tree. The search made $734{,}260$ visits and found $1{,}065$ nonisomorphic uncolorable terminal graphs.

For a second enumeration, we used a different generator for the basic graphs. Within each search tree it treated two graphs as duplicates only when their edge sets agreed in the original labeling. Both implementations used \textsc{nauty}~2.9.3~\cite{McKayPiperno2014} and the same routines for testing colorability and edge admissibility.

The two enumerations gave identical canonical lists of basic graphs. The second search made $35{,}045{,}495$ visits and reached an uncolorable terminal graph $1{,}982$ times. Up to isomorphism these were exactly the $1{,}065$ classes found by the first search. Both generators are included in the supplementary files.

\subsection{Exact Exclusions and the Unique Orthogonality Graph}
\label{app:lbpc-exclusions}

For each terminal graph, we ask whether distinct rays in $\C^6$ can realize its edges. A terminal graph can omit edges of $G$, so rays at nonadjacent vertices may also be orthogonal. For unit representatives $|r_i\rangle$ and their projectors $P_i$, we use the squared overlaps and real triple products defined in Appendix~\ref{app:m3-exact},
\begin{equation}
 p_{ij}=\operatorname{Tr}(P_iP_j)=|\langle r_i|r_j\rangle|^2,\qquad
 t_{ijk}=\operatorname{Re}\operatorname{Tr}(P_iP_jP_k).
 \label{eq:lbpc-moments}
\end{equation}
We have $p_{ii}=1$ and $0\leq p_{ij}<1$ for $i\ne j$. The triple products are symmetric in all three indices and satisfy $t_{iij}=p_{ij}$. If $ij$ is an edge, then $p_{ij}=t_{ijk}=0$ for every $k$. For each six-clique $B$, multiplying $\sum_{k\in B}P_k=I$ by $P_i$ or $P_iP_j$ and taking the real part of the trace gives
\begin{equation}
 \sum_{k\in B}p_{ik}=1,\qquad \sum_{k\in B}t_{ijk}=p_{ij}.
 \label{eq:lbpc-moment-sums}
\end{equation}

Each certificate specifies an integer linear combination of the equations. The sum gives either $0=c$ with $c\ne0$ or a value of $p_{ij}$ outside $[0,1)$ for some $i\ne j$. Adding edges preserves the contradiction, so the certificate also excludes every supergraph. In this way the certificates in the supplementary files exclude $1{,}064$ of the $1{,}065$ isomorphism classes (Table~\ref{tab:lbpc-search}).

\begin{table}[htbp]
\caption{Exact geometric tests for the 21-ray terminal graphs. Each isomorphism class is counted once.}
\label{tab:lbpc-search}
\centering
\begin{tabular}{@{}lr@{}}
\toprule
Outcome & Isomorphism classes\\
\midrule
Inconsistent pair equations & $1{,}001$\\
Squared overlap outside $[0,1)$ & $40$\\
Inconsistent triple equations & $23$\\
Surviving graph $L(K_7)$ & $1$\\
\midrule
Total & $1{,}065$\\
\bottomrule
\end{tabular}
\end{table}

To prove $G\cong L(K_7)$, consider the surviving terminal graph. It is a spanning subgraph of $G$ by Appendix~\ref{app:lbpc-search} and Table~\ref{tab:lbpc-search}. Denote its seven six-cliques by $B_1,\ldots,B_7$. Each pair $B_a,B_b$ shares exactly one vertex, and distinct pairs have distinct shared vertices, as one can check directly on this graph. Label the common vertex of $B_a$ and $B_b$ by the edge $ab$ of $K_7$.

Since $ab$ and $ac$ both belong to $B_a$, they are adjacent. Thus $G$ contains $L(K_7)$ as a spanning subgraph. Every vertex of $L(K_7)$ already has degree ten. The upper bound $\Delta(G)\leq10$ therefore gives $G\cong L(K_7)$.

\subsection{Determining the Ten Residual Rays}
\label{app:lbpc-residual}

\begin{figure}[H]
\centering
\includegraphics[width=\linewidth]{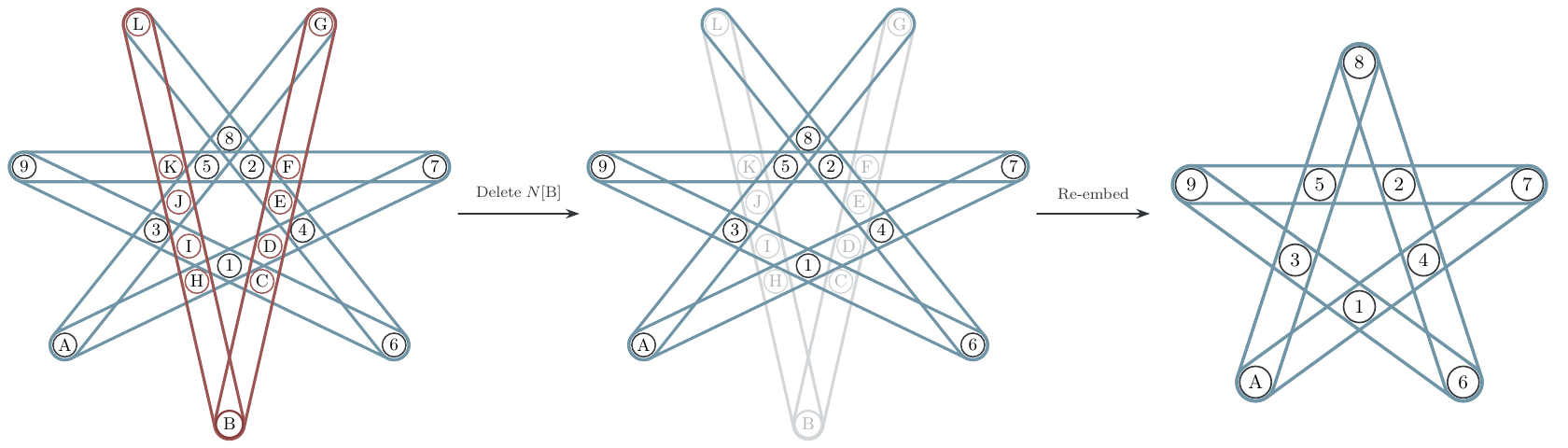}
\caption{Closed-neighborhood deletion in LBPC21. The highlighted ray $B$ in the left panel corresponds to $67$ in $L(K_7)$. Removing this ray and its ten neighbors leaves the five four-ray contexts of $H_5$ in the right panel. Capsules indicate contexts.}
\label{fig:lbpc21-cnd-h5}
\end{figure}

{To recover the rays from the graph, we first identify the five residual contexts with those of $H_5$.}
Denote by $ab$ the ray common to bases $B_a$ and $B_b$. Choose a unit vector $|h\rangle$ on ray $67$ as the proof state. The closed neighborhood of $67$ is $B_6\cup B_7$, the set of rays whose labels contain $6$ or $7$. Deleting it leaves the ten rays $ab$ with $1\leq a<b\leq5$. Their orthogonality graph is $L(K_5)$. For each $a=1,\ldots,5$, the four remaining rays of $B_a$ form a residual context, as shown in Figure~\ref{fig:lbpc21-cnd-h5}.

By Lemma~\ref{lem:cnd}, the ten residual rays with these five contexts give a GHZ proof with state $|h\rangle$. Denote by $T_1,\ldots,T_5$ the five contexts of $H_5$ in the order of Table~\ref{tab:ghz-templates},
\[
 (T_1,T_2,T_3,T_4,T_5)
 =(\ctx{2468},\ctx{1369},\ctx{2579},\ctx{147A},\ctx{358A}).
\]
Identify the residual context of $B_a$ with $T_a$. Ray $ab$ belongs to both $B_a$ and $B_b$, so its label $k_{ab}$ must be the unique element of $T_a\cap T_b$. For example, $T_1\cap T_2=\{6\}$ gives $k_{12}=6$. The same labeling identifies all five contexts and all 30 edges.

By Appendix~\ref{app:gram}, the projected event vectors $|x_{ab}\rangle=P_{ab}|h\rangle$ and the proof state have a unique Gram matrix of rank six. Each projected vector is nonzero and spans its ray. Hence the Gram matrix fixes the ten residual rays and ray $67$ up to a global unitary transformation.

We complete the bases in the coordinates of Eqs.~\eqref{eq:factor-form} and~\eqref{eq:factor-h5}. In these coordinates $|h\rangle=D_5b_5$, and $|x_{ab}\rangle$ is column $k_{ab}$ of $X_5=D_5A_5$.

\subsection{Completing the Seven Bases}
\label{app:lbpc-geometry}

The ten missing rays are $a6$ and $a7$ for $1\leq a\leq5$. For each first label, the two rays must complete the basis $B_a$. They therefore form an orthogonal pair in the two-dimensional subspace
\[
 E_a=\Span\{|x_{ab}\rangle:1\leq b\leq5,\ b\ne a\}^{\perp}.
\]
Since these four projected vectors sum to $|h\rangle$, we have $E_a\subseteq h^\perp$.

Each of the bases $B_6$ and $B_7$ contains ray $67$ and five mutually orthogonal rays, one from each $E_a$. They give distinct selections because $16$ and $17$ are orthogonal in $B_1$. To determine the bases $B_6$ and $B_7$ up to interchange, it suffices to show that at most two such selections are possible.

{We will express the other four rays of a selection in terms of the ray chosen from $E_1$. Their mutual orthogonality will then restrict this first choice.}
To construct a basis of each $E_a$, denote by $A_5|_{T_a}$ the submatrix of $A_5$ with the four columns indexed by $T_a$. The space $E_a$ is the orthogonal complement of the column space of $D_5(A_5|_{T_a})$. Thus a vector $D_5u$ belongs to $E_a$ precisely when
\[
 [D_5(A_5|_{T_a})]^\dagger D_5u
 =(A_5|_{T_a})^{\mathsf T}D_5^2u=0.
\]
The system has rational coefficients and two free variables. After row reduction we order the free variables by increasing index. Taking their values first as $(1,0)$ and then as $(0,1)$ gives two solutions. Denote the matrix with these solutions as columns by $U_a$. The columns of $D_5U_a$ form a basis of $E_a$.

A ray in $E_a$ therefore has a representative $D_5U_az$ with $z\in\C^2\setminus\{0\}$. With $M=16D_5^2$ and $C_{ab}=U_a^{\mathsf T}MU_b$, the orthogonality condition becomes
\[
 D_5U_az\perp D_5U_bw
 \quad\Longleftrightarrow\quad
 z^\dagger C_{ab}w=0.
\]

Fix ray $16$ in $B_6$ and represent it by $D_5U_1z$, where $z=(z_0,z_1)^{\mathsf T}\ne0$. For each $b=2,\ldots,5$, ray $b6$ must lie in $E_b$ and be orthogonal to $16$. Its coordinates $w=(w_0,w_1)^{\mathsf T}$ therefore satisfy
\[
 pw_0+qw_1=0,\qquad (p,q)=z^\dagger C_{1b}.
\]
Substituting the matrices gives $\det C_{1b}\ne0$. Thus $p$ and $q$ cannot both vanish, and every nonzero solution is proportional to $(-q,p)^{\mathsf T}$. Once the first ray is fixed, this determines ray $b6$ uniquely.

Since $(p,q)^{\mathsf T}=C_{1b}^{\mathsf T}\overline z$, a representative of $b6$ is
\begin{equation}
 D_5U_b\begin{pmatrix}-q\\p\end{pmatrix}
 =D_5U_bF_b\overline z,\qquad
 F_b=\begin{pmatrix}0&-1\\1&0\end{pmatrix}C_{1b}^{\mathsf T}.
 \label{eq:lbpc-completion-rays}
\end{equation}

Equation~\eqref{eq:lbpc-completion-rays} makes all four rays $26,36,46,56$ orthogonal to $16$. They must also be mutually orthogonal. Of the six conditions this imposes, $26\perp36$ and $26\perp46$ already leave at most two possibilities for $16$.

By Eq.~\eqref{eq:lbpc-completion-rays}, these two conditions give
\[
 (F_2\overline z)^\dagger C_{2b}(F_b\overline z)=0
 \qquad(b=3,4).
\]
Substitution of the matrices and cancellation of nonzero factors give the two equations
\begin{equation}
 \begin{aligned}
 |z_0|^2-18\operatorname{Re}(\overline z_0z_1)+6|z_1|^2&=0,\\
 |z_0|^2+12\operatorname{Re}(\overline z_0z_1)-39|z_1|^2&=0.
 \end{aligned}
 \label{eq:lbpc-slopes-system}
\end{equation}
The first equation rules out $z_0=0$. We can therefore rescale the vector to $z=(1,s)^{\mathsf T}$. The two equations then give $|s|^2=1/21$ and $\operatorname{Re}s=1/14$, so the only possible values are
\[
 s_\pm=\tfrac1{14}\pm\tfrac{5\sqrt3}{42}\,\mathrm i .
\]

Applying the same argument to ray $17$ in $B_7$ gives the same two possibilities. Since $16\perp17$, the rays have distinct values of $s$. One must correspond to $s_+$ and the other to $s_-$. Equation~\eqref{eq:lbpc-completion-rays} then fixes the remaining eight rays.

Interchanging the basis labels 6 and 7 exchanges $a6$ with $a7$ for each $a=1,\ldots,5$ and fixes the other eleven rays. Thus the two assignments give the same unordered set of 21 rays. The construction of LBPC21~\cite{LisonekEtAl2014} realizes this set, proving Theorem~\ref{thm:lbpc-unique}.

To see why Theorem~\ref{thm:lbpc-unique} allows relabeling, suppose that a unitary $U$ took every ray of one completion to the ray with the same label in the other. The two completions agree on ray $67$ and on the ten residual rays. Hence $U$ preserves ray $67$ and commutes with every residual projector $P_{ab}$. We may choose the overall phase of $U$ so that $U|h\rangle=|h\rangle$. It follows that
\[
 U|x_{ab}\rangle
 =UP_{ab}|h\rangle
 =P_{ab}U|h\rangle
 =|x_{ab}\rangle.
\]
These ten vectors span $\C^6$, forcing $U=I$. But the rays labeled $16$ in the two completions are orthogonal, so the identity cannot map one to the other.

Thus, up to a global unitary transformation, $L(K_7)$ has exactly two labeled realizations in $\C^6$ and a single unlabeled realization, LBPC21.


\begin{thebibliography}{99}
\small
\raggedright

\bibitem{Bell1966}
Bell, J.S. On the Problem of Hidden Variables in Quantum Mechanics.
\href{https://doi.org/10.1103/RevModPhys.38.447}{\emph{Rev. Mod. Phys.}
\textbf{1966}, \emph{38}, 447--452}.

\bibitem{KochenSpecker1967}
Kochen, S.; Specker, E.P. The Problem of Hidden Variables in Quantum
Mechanics. \href{https://doi.org/10.1512/iumj.1968.17.17004}{\emph{J. Math. Mech.} \textbf{1967}, \emph{17}, 59--87}.

\bibitem{Mermin1990}
Mermin, N.D. Simple Unified Form for the Major No-Hidden-Variables Theorems.
\href{https://doi.org/10.1103/PhysRevLett.65.3373}{\emph{Phys. Rev. Lett.}
\textbf{1990}, \emph{65}, 3373--3376}.

\bibitem{Mermin1993}
Mermin, N.D. Hidden Variables and the Two Theorems of John Bell.
\href{https://doi.org/10.1103/RevModPhys.65.803}{\emph{Rev. Mod. Phys.}
\textbf{1993}, \emph{65}, 803--815}.

\bibitem{Cabello1994}
Cabello, A. A Simple Proof of the Kochen--Specker Theorem.
\href{https://doi.org/10.1088/0143-0807/15/4/004}{\emph{Eur. J. Phys.}
\textbf{1994}, \emph{15}, 179--183}.

\bibitem{Peres1991}
Peres, A. Two Simple Proofs of the Kochen--Specker Theorem.
\href{https://doi.org/10.1088/0305-4470/24/4/003}{\emph{J. Phys. A: Math.
Gen.} \textbf{1991}, \emph{24}, L175--L178}.

\bibitem{Kernaghan1994}
Kernaghan, M. Bell--Kochen--Specker Theorem for 20 Vectors.
\href{https://doi.org/10.1088/0305-4470/27/21/007}{\emph{J. Phys. A: Math.
Gen.} \textbf{1994}, \emph{27}, L829--L830}.

\bibitem{Peres1993}
Peres, A. \href{https://doi.org/10.1007/0-306-47120-5}{\emph{Quantum Theory: Concepts and Methods}};
Kluwer Academic Publishers: Dordrecht, The Netherlands, 1993; Plate~II, p.~114.

\bibitem{CabelloEtAl1996}
Cabello, A.; Estebaranz, J.M.; Garc\'ia-Alcaine, G. Bell--Kochen--Specker
Theorem: A Proof with 18 Vectors.
\href{https://doi.org/10.1016/0375-9601(96)00134-X}{\emph{Phys. Lett. A}
\textbf{1996}, \emph{212}, 183--187}.

\bibitem{Peres2003}
Peres, A. What's Wrong with These Observables?
\href{https://doi.org/10.1023/A:1026000614638}{\emph{Found. Phys.}
\textbf{2003}, \emph{33}, 1543--1547}.

\bibitem{XuChenGuehne2020}
Xu, Z.-P.; Chen, J.-L.; G\"uhne, O. Proof of the Peres Conjecture for
Contextuality.
\href{https://doi.org/10.1103/PhysRevLett.124.230401}{\emph{Phys. Rev. Lett.}
\textbf{2020}, \emph{124}, 230401}.

\bibitem{CabelloSeveriniWinter2014}
Cabello, A.; Severini, S.; Winter, A. Graph-Theoretic Approach to Quantum
Correlations.
\href{https://doi.org/10.1103/PhysRevLett.112.040401}{\emph{Phys. Rev. Lett.}
\textbf{2014}, \emph{112}, 040401}.

\bibitem{UijlenWesterbaan2016}
Uijlen, S.; Westerbaan, B. A Kochen--Specker System Has at Least 22 Vectors.
\href{https://doi.org/10.1007/s00354-016-0202-5}{\emph{New Gener. Comput.}
\textbf{2016}, \emph{34}, 3--23}.

\bibitem{PavicicEtAl2005}
Pavi\v{c}i\'c, M.; Merlet, J.-P.; McKay, B.; Megill, N.D. Kochen--Specker
Vectors.
\href{https://doi.org/10.1088/0305-4470/38/7/013}{\emph{J. Phys. A: Math.
Gen.} \textbf{2005}, \emph{38}, 1577--1592}.

\bibitem{KirchwegerEtAl2023}
Kirchweger, M.; Peitl, T.; Szeider, S. Co-Certificate Learning with SAT Modulo
Symmetries. In \href{https://doi.org/10.24963/ijcai.2023/216}{\emph{Proceedings
of the Thirty-Second International Joint Conference on Artificial Intelligence
(IJCAI-23)}}, Macao, China, 19--25 August 2023; pp.~1944--1953.

\bibitem{LiBrightGanesh2024}
Li, Z.; Bright, C.; Ganesh, V. A SAT Solver + Computer Algebra Attack on the
Minimum Kochen--Specker Problem. In
\href{https://doi.org/10.24963/ijcai.2024/210}{\emph{Proceedings of the
Thirty-Third International Joint Conference on Artificial Intelligence
(IJCAI-24)}}, Jeju, Republic of Korea, 3--9 August 2024; pp.~1898--1906.

\bibitem{LiGanesh2026}
Li, Z.; Ganesh, V. Climbing the SkyLadder: A Certified Lower Bound of 25 for
Kochen--Specker Sets in $\R^3$.
\href{https://arxiv.org/abs/2611.35799}{\emph{arXiv} \textbf{2026},
arXiv:2611.35799}.

\bibitem{LisonekEtAl2014}
Lison\v{e}k, P.; Badzi\k{a}g, P.; Portillo, J.R.; Cabello, A. Kochen--Specker
Set with Seven Contexts.
\href{https://doi.org/10.1103/PhysRevA.89.042101}{\emph{Phys. Rev. A}
\textbf{2014}, \emph{89}, 042101}.

\bibitem{YuOh2011}
Yu, S.; Oh, C.H. Minimal Kochen--Specker Theorem in Finite Dimensions.
\href{https://arxiv.org/abs/1112.5513}{\emph{arXiv} \textbf{2011},
arXiv:1112.5513}.

\bibitem{XuSahaBhartiCabello2024}
Xu, Z.-P.; Saha, D.; Bharti, K.; Cabello, A. Certifying Sets of Quantum
Observables with Any Full-Rank State.
\href{https://doi.org/10.1103/PhysRevLett.132.140201}{\emph{Phys. Rev. Lett.}
\textbf{2024}, \emph{132}, 140201}.

\bibitem{ChristofidesEtAl2013}
Christofides, D.; Edwards, K.; King, A.D. A Note on Hitting Maximum and
Maximal Cliques with a Stable Set.
\href{https://doi.org/10.1002/jgt.21684}{\emph{J. Graph Theory}
\textbf{2013}, \emph{73}, 354--360}.

\bibitem{ArendsEtAl2011}
Arends, F.; Ouaknine, J.; Wampler, C.W. On Searching for Small Kochen--Specker Vector Systems.
In \href{https://doi.org/10.1007/978-3-642-25870-1_4}{\emph{Graph-Theoretic Concepts in Computer Science}};
Lecture Notes in Computer Science, Vol.~6986; Springer: Berlin/Heidelberg, Germany, 2011; pp.~23--34.

\bibitem{Hall1935}
Hall, P. On Representatives of Subsets.
\href{https://doi.org/10.1112/jlms/s1-10.37.26}{\emph{J. Lond. Math. Soc.}
\textbf{1935}, \emph{10}, 26--30}.

\bibitem{TrandafirCabello2025}
Trandafir, S.; Cabello, A. Two fundamental solutions to the rigid Kochen--Specker set problem
and the solution to the minimal Kochen--Specker set problem under one assumption.
\href{https://doi.org/10.1103/PhysRevA.111.052204}{\emph{Phys. Rev. A}
\textbf{2025}, \emph{111}, 052204}.

\bibitem{CabelloEtAl2005}
Cabello, A.; Estebaranz, J.M.; Garc\'ia-Alcaine, G. Recursive Proof of the
Bell--Kochen--Specker Theorem in Any Dimension $n>3$.
\href{https://doi.org/10.1016/j.physleta.2005.03.067}{\emph{Phys. Lett. A}
\textbf{2005}, \emph{339}, 425--429}.

\bibitem{PavicicWaegell2024}
Pavi\v{c}i\'c, M.; Waegell, M. Generation of Kochen--Specker contextual sets in
higher dimensions by dimensional upscaling whose complexity does not scale with
dimension and their applications.
\href{https://doi.org/10.1103/PhysRevA.110.012205}{\emph{Phys. Rev. A}
\textbf{2024}, \emph{110}, 012205}.

\bibitem{McKayPiperno2014}
McKay, B.D.; Piperno, A. Practical Graph Isomorphism, II.
\href{https://doi.org/10.1016/j.jsc.2013.09.003}{\emph{J. Symb. Comput.}
\textbf{2014}, \emph{60}, 94--112}.

\bibitem{PeyrlParrilo2008}
Peyrl, H.; Parrilo, P.A. Computing Sum of Squares Decompositions with
Rational Coefficients.
\href{https://doi.org/10.1016/j.tcs.2008.09.025}{\emph{Theor. Comput. Sci.}
\textbf{2008}, \emph{409}, 269--281}.

\bibitem{DostertDeLaatMoustrou2021}
Dostert, M.; de Laat, D.; Moustrou, P. Exact Semidefinite Programming Bounds
for Packing Problems.
\href{https://doi.org/10.1137/20M1351692}{\emph{SIAM J. Optim.}
\textbf{2021}, \emph{31}, 1433--1458}.

\bibitem{NautyGuide2025}
McKay, B.D.; Piperno, A. \href{https://pallini.di.uniroma1.it/nug29.pdf}{\emph{nauty and Traces User's Guide}},
Version 2.9.0, 2025; pp.~101--102.

\bibitem{Lovasz1979}
Lov\'asz, L. On the Shannon Capacity of a Graph.
\href{https://doi.org/10.1109/TIT.1979.1055985}{\emph{IEEE Trans. Inf. Theory}
\textbf{1979}, \emph{25}, 1--7}.

\bibitem{AcinEtAl2017}
Ac\'in, A.; Duan, R.; Roberson, D.E.; Sainz, A.B.; Winter, A.
A New Property of the Lov\'asz Number and Duality Relations between Graph Parameters.
\href{https://doi.org/10.1016/j.dam.2016.04.028}{\emph{Discrete Appl. Math.}
\textbf{2017}, \emph{216}, 489--501}.

\bibitem{DiamondBoyd2016}
Diamond, S.; Boyd, S. CVXPY: A Python-Embedded Modeling Language for Convex Optimization.
\href{https://jmlr.org/papers/v17/15-408.html}{\emph{J. Mach. Learn. Res.}
\textbf{2016}, \emph{17}(83), 1--5}.

\bibitem{AgrawalEtAl2018}
Agrawal, A.; Verschueren, R.; Diamond, S.; Boyd, S. A Rewriting System for Convex Optimization Problems.
\href{https://doi.org/10.1080/23307706.2017.1397554}{\emph{J. Control Decis.}
\textbf{2018}, \emph{5}, 42--60}.

\bibitem{GoulartChen2026}
Goulart, P.J.; Chen, Y. Clarabel: An Interior-Point Solver for Conic Programs with Quadratic Objectives.
\href{https://doi.org/10.1007/s12532-026-00320-7}{\emph{Math. Program. Comput.}
\textbf{2026}, \emph{18}, 1279--1361}.

\end{thebibliography}
\end{document}